\PassOptionsToPackage{unicode}{hyperref}
\PassOptionsToPackage{hyphens}{url}
\PassOptionsToPackage{dvipsnames,svgnames,x11names}{xcolor}
\documentclass[12pt]{article}

\usepackage{amsmath,amssymb}
\usepackage{amsthm}
\usepackage{iftex}
\ifPDFTeX
  \usepackage[T1]{fontenc}
  \usepackage[utf8]{inputenc}
  \usepackage{textcomp} 
\else 
  \usepackage{unicode-math}
  \defaultfontfeatures{Scale=MatchLowercase}
  \defaultfontfeatures[\rmfamily]{Ligatures=TeX,Scale=1}
\fi
\usepackage{lmodern}
\ifPDFTeX\else  
\fi
\IfFileExists{upquote.sty}{\usepackage{upquote}}{}
\IfFileExists{microtype.sty}{
  \usepackage[]{microtype}
  \UseMicrotypeSet[protrusion]{basicmath} 
}{}
\makeatletter
\@ifundefined{KOMAClassName}{
  \IfFileExists{parskip.sty}{%
    \usepackage{parskip}
  }{
    \setlength{\parindent}{0pt}
    \setlength{\parskip}{6pt plus 2pt minus 1pt}}
}{
  \KOMAoptions{parskip=half}}
\makeatother
\usepackage{xcolor}
\makeatletter
\ifx\paragraph\undefined\else
  \let\oldparagraph\paragraph
  \renewcommand{\paragraph}{
    \@ifstar
      \xxxParagraphStar
      \xxxParagraphNoStar
  }
  \newcommand{\xxxParagraphStar}[1]{\oldparagraph*{#1}\mbox{}}
  \newcommand{\xxxParagraphNoStar}[1]{\oldparagraph{#1}\mbox{}}
\fi
\ifx\subparagraph\undefined\else
  \let\oldsubparagraph\subparagraph
  \renewcommand{\subparagraph}{
    \@ifstar
      \xxxSubParagraphStar
      \xxxSubParagraphNoStar
  }
  \newcommand{\xxxSubParagraphStar}[1]{\oldsubparagraph*{#1}\mbox{}}
  \newcommand{\xxxSubParagraphNoStar}[1]{\oldsubparagraph{#1}\mbox{}}
\fi
\makeatother

\usepackage{longtable,booktabs,array}
\usepackage{calc} 
\usepackage{etoolbox}
\makeatletter
\patchcmd\longtable{\par}{\if@noskipsec\mbox{}\fi\par}{}{}
\makeatother
\IfFileExists{footnotehyper.sty}{\usepackage{footnotehyper}}{\usepackage{footnote}}
\makesavenoteenv{longtable}
\usepackage{graphicx}
\makeatletter
\def\maxwidth{\ifdim\Gin@nat@width>\linewidth\linewidth\else\Gin@nat@width\fi}
\def\maxheight{\ifdim\Gin@nat@height>\textheight\textheight\else\Gin@nat@height\fi}
\makeatother
\setkeys{Gin}{width=\maxwidth,height=\maxheight,keepaspectratio}
\makeatletter
\def\fps@figure{htbp}
\makeatother

\makeatletter
\@ifpackageloaded{caption}{}{\usepackage{caption}}
\AtBeginDocument{%
\ifdefined\contentsname
  \renewcommand*\contentsname{Table of contents}
\else
  \newcommand\contentsname{Table of contents}
\fi
\ifdefined\listfigurename
  \renewcommand*\listfigurename{List of Figures}
\else
  \newcommand\listfigurename{List of Figures}
\fi
\ifdefined\listtablename
  \renewcommand*\listtablename{List of Tables}
\else
  \newcommand\listtablename{List of Tables}
\fi
\ifdefined\figurename
  \renewcommand*\figurename{Figure}
\else
  \newcommand\figurename{Figure}
\fi
\ifdefined\tablename
  \renewcommand*\tablename{Table}
\else
  \newcommand\tablename{Table}
\fi
}
\@ifpackageloaded{float}{}{\usepackage{float}}
\floatstyle{ruled}
\@ifundefined{c@chapter}{\newfloat{codelisting}{h}{lop}}{\newfloat{codelisting}{h}{lop}[chapter]}
\floatname{codelisting}{Listing}

\makeatother
\makeatletter
\@ifpackageloaded{caption}{}{\usepackage{caption}}
\@ifpackageloaded{subcaption}{}{\usepackage{subcaption}}
\makeatother

\ifLuaTeX
  \usepackage{selnolig}  
\fi
\usepackage[]{natbib}
\usepackage{bookmark}

\IfFileExists{xurl.sty}{\usepackage{xurl}}{} 
\hypersetup{
  pdftitle={Title},
  pdfauthor={Author 1; Author 2},
  pdfkeywords={3 to 6 keywords, that do not appear in the title},
  colorlinks=true,
  linkcolor={blue},
  filecolor={Maroon},
  citecolor={Blue},
  urlcolor={Blue},
  pdfcreator={LaTeX via pandoc}}

\usepackage{enumitem}
\usepackage{bm} 
\usepackage{amsmath, amssymb}
\usepackage{mathrsfs} 
\usepackage{bbm}      
\usepackage{color}

\DeclareMathOperator*{\argmin}{arg\,min}

\DeclareMathOperator{\tr}{tr}
\DeclareMathOperator{\diag}{diag}

\DeclareMathOperator{\vecop}{vec}

\DeclareMathOperator{\Var}{Var}

   \newcommand{\vu}{\bm{u}}
\newcommand{\vv}{\bm{v}}

\newcommand{\vA}{\bm{A}}   
\newcommand{\vE}{\bm{E}}  \newcommand{\vG}{\bm{G}} \newcommand{\vH}{\bm{H}}
   
   \newcommand{\vQ}{\bm{Q}}
\newcommand{\vR}{\bm{R}} \newcommand{\vS}{\bm{S}}  \newcommand{\vU}{\bm{U}}
\newcommand{\vV}{\bm{V}}  \newcommand{\vX}{\bm{X}} 
\newcommand{\vZ}{\bm{Z}}

\newcommand{\vxi}{\bm{\xi}}

\newcommand{\vDelta}{\bm{\Delta}}
\newcommand{\vTheta}{\bm{\Theta}}

\newcommand{\vXi}{\bm{\Xi}}

\newcommand{\vSigma}{\bm{\Sigma}}

\newcommand{\trans}{^{\top}}
\newcommand{\lan}{\left\langle}
\newcommand{\ran}{\right\rangle}

\newcommand{\mbR}{\mathbb{R}} 
 
\newcommand{\mbE}{\mathbb{E}}

\newcommand{\mbI}{\mathbb{I}}
\newcommand{\mbP}{\mathbb{P}}

\newcommand{\calA}{\mathcal{A}} \newcommand{\calB}{\mathcal{B}} \newcommand{\calC}{\mathcal{C}}
\newcommand{\calD}{\mathcal{D}} \newcommand{\calE}{\mathcal{E}} \newcommand{\calF}{\mathcal{F}}
  \newcommand{\calI}{\mathcal{I}}
  \newcommand{\calL}{\mathcal{L}}
\newcommand{\calM}{\mathcal{M}} \newcommand{\calN}{\mathcal{N}} 
\newcommand{\calP}{\mathcal{P}}  
\newcommand{\calS}{\mathcal{S}} \newcommand{\calT}{\mathcal{T}} \newcommand{\calU}{\mathcal{U}}
  \newcommand{\calX}{\mathcal{X}}

\newcommand{\wt}[1]{\widetilde{#1}} 
\newcommand{\wh}[1]{\widehat{#1}} 
\newcommand{\ol}[1]{\overline{#1}} 

\newcommand{\eq}[1]{\begin{equation*}#1\end{equation*}}
\newcommand{\eqn}[1]{\begin{equation}#1\end{equation}}
\newcommand{\al}[1]{\begin{align*}#1\end{align*}}
\newcommand{\aln}[1]{\begin{align}#1\end{align}}

\newcommand{\nn}{\nonumber}

\newcommand{\vThetaBatch}[1]{\wh{\vTheta}^{(#1)}}
\newcommand{\wThetaBatch}[1]{\wt{\vTheta}^{(#1)}} 
 
\newcommand{\up}[1]{^{(#1)}}

\usepackage{algorithmic}
\usepackage{pythonhighlight}
\newcommand{\KwDef}{\textbf{Definition:}~}

\usepackage{lmodern}
\usepackage{comment}
\usepackage[ruled,vlined]{algorithm2e}

\newtheorem{assumption}{Assumption}
 
\newtheorem{theorem}{{Theorem}}
\newtheorem{lemma}{{Lemma}}
\newtheorem{rmk}{{Remark}}

\newcommand{\anon}{1}

\def\teal{\bf\color{teal}}

\usepackage{multirow}

\begin{document}

\def\spacingset#1{\renewcommand{\baselinestretch}%
{#1}\small\normalsize} \spacingset{1}


\if1\anon
{
  \title{\bf Online inference of generalized high-dimensional trace regression with streaming data}
\author{
Ling Peng$^{a,b}$, Yue Wang$^{c}$\footnote{wangyue5@ustc.edu.cn}, Xiaohui Liu$^{b}$ Heng Lian$^{d,e}$
\\
\begin{tabular}{l} 
{\small\it$^a$ School of Statistics and Data Science, Jiangxi University of Finance and Economics,}\\
{\small\it $\;\; $ Nanchang, Jiangxi, China}\\
{\small\it$^b$ Philosophy and Social Sciences Laboratory of Data Science in Finance and Economics}\\
{\small\it $\;\; $ at the Ministry of Education, Jiangxi University of Finance and Economics,}\\
{\small\it $\;\; $ Nanchang, Jiangxi, China}\\
{\small\it$^c$ Faculty of Business for Science and Technology, School of Management,}\\ {\small\it $\;\; $University of Science and Technology of China, Hefei, China}\\
{\small\it$^d$ City University of Hong Kong Shenzhen Research Institute, Shenzhen, China}\\
{\small\it$^e$ Department of Mathematics, City University of Hong Kong, Hong Kong, China}
\end{tabular}
} 
\date{}          
\maketitle

} \fi

\if0\anon
{
  \bigskip
  \bigskip
  \bigskip
  \begin{center}
    {\LARGE\bf Title}
\end{center}
  \medskip
} \fi

\bigskip
\begin{abstract} Generalized trace regression provides a flexible framework for
matrix-valued covariates, but statistical inference becomes challenging when the coefficient matrix is high-dimensional and low-rank, and the data arrive sequentially.
We study generalized high-dimensional trace regression under a streaming (batchwise) setting and develop an online procedure for inference on a generic linear functional $\theta^*=\lan \vA,\vTheta^*\ran$, where $\vA$ is the test matrix chosen to target different properties of  matrix-type regression coefficient $\vTheta^*$.
Our method combines (i) an online nuclear-norm penalized estimator obtained from a quadratic surrogate of past likelihoods, and (ii) an online debiasing step based on a calibration direction that approximately inverts the Fisher-information operator using only batchwise summary statistics.
We establish nonasymptotic error bounds for both the online low-rank estimator and the online calibration direction. 
As a consequence, we prove the asymptotic normality of the proposed online debiased estimator and provide valid confidence intervals. We allow the number of batches to grow with the cumulative sample size under very mild scaling conditions. Numerical studies and an application to the bike sharing dataset confirm the effectiveness of the proposed method.
\end{abstract}

\noindent%
\vfill

\newpage
\spacingset{1} 

\section{Introduction}\label{sec-intro}

Trace regression and its generalized extensions provide a principled and highly useful framework for learning from matrix-valued covariates, where the parameter of interest is itself a matrix and the signal is often well captured by a low-rank structure \citep{rohde2011estimation,koltchinskii2011nuclear,negahban11}.
By modeling responses through inner products of the form $\lan \vX,\vTheta^*\ran$, trace regression naturally encodes interactions across two sets of entities.
Such matrix-type predictors arise routinely in modern applications, including real-time recommendation and advertising (user--item interactions) \citep{koren2009matrix}, network and social sensing \citep{zhang2022mc2g}, spatiotemporal monitoring \citep{chen2021low}, and image/video analytics \citep{IEEEIFSzhang2024}. Low-rank modeling and nuclear-norm regularization have become standard tools for such problems \citep{fazel2002matrix,candes2009exact,recht2010guaranteed,candes2010powerful,keshavan2010matrix}.

Beyond point estimation, many applications demand \emph{statistical inference} for matrix-valued parameters, such as confidence intervals and hypothesis tests for individual entries, block averages, or more general linear functionals. Compared with estimation and prediction, rigorous inference for high-dimensional low-rank matrices is relatively less studied and technically more delicate due to regularization-induced bias and the need to characterize uncertainty in a structured parameter space.  Existing work in this direction includes inference and uncertainty quantification for (noisy) matrix completion \citep{chen2021inference}, as well as related debiasing ideas developed for high-dimensional regression \citep{zhang2014confidence,van2014asymptotically,javanmard2014confidence}.

Moreover, modern data are often generated continuously, and  observations arrive sequentially in time-ordered batches \citep{luosongjrss20, luo2023online,XiestreamingJOE25, raostreamingsinica26}. Batchwise arrival is prevalent in practice: data may be logged and uploaded periodically, processed in mini-batches for efficiency, or stored temporarily and then discarded to meet storage constraints.   Consequently, the learning algorithm must be online/renewable: it must update the current estimate when a new batch arrives while avoiding repeated full-data refitting and without keeping the raw historical samples. 
This batchwise streaming regime is particularly challenging for high-dimensional low-rank models.
First, the optimization problem is non-smooth and high-dimensional due to the nuclear-norm penalty that enforces low rank, while streaming constraints rule out repeated full-data refitting or repeated access to past gradients.
Second, the object needed for inference is not merely a point estimate of $\vTheta^*$ but an estimator whose distribution can be characterized accurately enough to form confidence intervals for generic linear functionals $\theta^*=\lan \vA,\vTheta^*\ran$. This is  difficult because nuclear-norm regularization induces shrinkage bias that does not vanish automatically at the inference scale. A standard remedy in high-dimensional inference is debiasing/desparsifying, as developed for lasso-type estimators \citep{zhang2014confidence,van2014asymptotically,javanmard2014confidence} and more recently adapted to certain low-rank matrix problems \citep{chen2021inference}. Third, in generalized trace regression, the curvature (Fisher-information) operator depends on the unknown signal and must be approximated stably using only limited, batchwise information.
In the online streaming regime, one cannot simply form and invert an empirical Hessian built from all past samples.
A theory that justifies inference must therefore control the approximation error introduced by any surrogate/summary used to represent past likelihood contributions and the propagation of these errors across many sequential updates.
The above issues become even more delicate when the number of batches $b$ is large. In long-running streams, $b$ can be of the same order as, or even much larger than, the per-batch sample size.

A tempting solution is to adopt stochastic-gradient type methods (SGD). While SGD and its variants are attractive for scalable optimization, they are typically not well suited for inference-oriented procedures in our setting.
One practical issue is that their performance depends critically on the step-size choice and other hyperparameters; tuning them is notoriously difficult in high-dimensional non-smooth problems.
From a statistical perspective, classical SGD is more suited for individual data points or very small mini-batches arriving in each step \citep{duchi2011adaptive,hazan2016introduction}.
Finally, for generalized models, inference requires accurate curvature information.
SGD updates do not directly produce a reliable approximation to the Fisher-information operator and often require additional machinery (e.g., iterate averaging \citep{polyak1992acceleration}) that is difficult to combine with nuclear-norm regularization and long streams.
These considerations motivate the development of an alternative online procedure that is tailored to low-rank penalized estimation \emph{and} to valid inference more suited for larger batch sizes.

We herein develop an online inference framework for generalized high-dimensional trace regression that is compatible with batchwise streaming.
Concretely, our approach has two coupled components.

\emph{(i) Online nuclear-norm penalized estimation via quadratic surrogates.} Instead of refitting the full penalized likelihood whenever a new batch arrives, we maintain a low-rank estimate by minimizing an objective that combines the current-batch likelihood with a quadratic surrogate that summarizes the contribution of past batches.
Crucially, this surrogate can be updated using batchwise summary statistics (such as score and curvature-type quantities evaluated at the current iterate), without storing the raw historical samples.
This yields an estimator that is stable across many updates.

\emph{(ii) Online debiasing via a streaming calibration direction.}
To enable inference for $\theta^*=\lan \vA,\vTheta^*\ran$, we correct the shrinkage bias induced by nuclear-norm penalization through a debiasing step.
The key ingredient is a calibration direction that approximately inverts the Fisher-information operator in the direction of interest.
We show how to compute this direction online, using only batchwise summary information, by solving a carefully constructed optimization problem that tracks the inverse-information action \emph{without inverting a full high-dimensional Hessian.}

Our method is built upon the pioneering works of \cite{luosongjrss20,luo2023online}, who proposed efficient renewable estimation strategies for streaming data.
Our theoretical analysis establishes nonasymptotic error bounds for both components and shows that the debiased online estimator is asymptotically normal. 
The rest of the article is organized as follows. Section \ref{sec-meth} introduces the online nuclear-norm penalized estimator and the online debiasing procedure. Section \ref{sec:theory} establishes theoretical guarantees, including nonasymptotic error bounds and asymptotic normality of the debiased estimator. Section \ref{simu} presents simulation studies to evaluate the finite-sample performance of the proposed method. Section \ref{real} applies the method to a bike sharing dataset. Finally, Section \ref{sec-conc} concludes with a discussion. All technical proofs and auxiliary lemmas are deferred to the supplementary material.


\section{Methodologies}\label{sec-meth}

In this section, we present our streaming-data estimator for generalized high-dimensional trace regression, consisting of two parts: (i)  an online nuclear-norm penalized estimator that updates a low-rank estimate of $\vTheta^*$ as each new batch arrives, and (ii) an online debiased estimator that corrects the shrinkage bias to facilitate inferences.

 Consider a streaming setup in which data arrive in $b$ batches $\calD_b^*=\{D_1,D_2,\ldots, D_b\}$ with the $j$-th batch denoted by $D_j$ for $j=1,\ldots, b$. Each batch $D_j$ contains $n_j=|D_j|$ samples, and we denote by $N_b=\sum_{j=1}^b n_j$ the cumulative sample size after $b$ streaming batches.  The sample $(\vX_i,Y_i)\in \mbR^{d_1\times d_2}\times \mbR$ is independent and identically distributed (i.i.d.), generated from the generalized linear model (GLM) with the conditional density of the response given by the exponential family
\eq{
    f(Y|\vX; \vTheta^*)=c(Y,\psi)\exp\left(\frac{Y\lan \vTheta^*,\vX \ran-\phi(\lan \vTheta^*,\vX \ran)}{\psi}\right),
}
where $\psi$ is the dispersion parameter, and $c(\cdot)$ and $\phi(\cdot)$ are known functions. Since $\psi$ and $c(\cdot)$ will play no role in estimation in the current study, we assume $\psi=1$ without loss of generality. The underlying matrix-type regression coefficient $\vTheta^*\in \mbR^{d_1\times d_2}$ is of our interest, which is assumed to be low-rank with rank $r\ll d_1\wedge d_2$. Here, $\lan \vTheta^*, \vX \ran = \tr(\vX\trans \vTheta^*) = \vecop(\vX)\trans \vecop(\vTheta^*)$, with $\tr(\cdot)$ being the trace and $\vecop(\cdot)$ the vectorization operator that stacks the columns of a matrix into a single column vector. 
 
To estimate $\vTheta^*$, the most straightforward estimator is the minimizer of the negative log-likelihood function
\eq{
\ell(\vTheta;\vX,Y)=\phi(\lan \vTheta, \vX\ran)-Y\lan \vTheta, \vX\ran.
}
To simplify the notation, we shall hereafter abbreviate $\ell(\vTheta;\vX,Y)$ as $\ell(\vTheta)$. Therefore, based on the cumulative dataset $\calD_b^*$, for the generalized trace regression model, the regularized offline estimator is considered as:
\eqn{
\bar\vTheta\up{b} :=\argmin_{\vTheta\in \mbR^{d_1\times d_2}} \left\{\frac{1}{N_b}\sum_{(\vX_i,Y_i)\in \calD_b^*}\left[\phi(\lan \vTheta, \vX_i\ran)-Y_i\lan \vTheta, \vX_i\ran\right]+\lambda_b\|\vTheta\|_*\right\}, \label{eqn:off}
}
where $\|\cdot\|_*$ is the nuclear norm and $\lambda_b>0$ is the regularization parameter that controls model complexity. Due to the nuclear norm penalty, the resulting estimator is generally biased, which makes it hard to obtain its asymptotic distribution. Furthermore, the optimization in \eqref{eqn:off} requires refitting using all past data whenever a new batch arrives, which is inaccessible in the streaming data setup. To address these issues, we need to develop an online estimation and inference procedure for the high-dimensional streaming matrix data.

\subsection{Online nuclear-norm penalized estimator}
For a single observation $(\vX_i,Y_i)$, the per-sample negative log-likelihood is
\eq{
\ell_i(\vTheta)
= \phi\left(\lan\vTheta,\vX_i\ran\right)-Y_i \lan \vTheta,\vX_i\ran.
}
 We denote the aggregated loss function over all $b$ batches as $\sum_{j=1}^b \calL\up{j}(\vTheta)$, where
$
\calL\up{j}(\vTheta)=\sum_{(\vX_i,Y_i)\in D_j}\ell_i(\vTheta)$ is the loss for batch $j$. Correspondingly, the score function for batch $j$ is defined as
\eq{
\vS\up{j}(\vTheta):=\sum_{(\vX_i,Y_i)\in D_j}\left[\phi'\left(\lan\vTheta,\vX_i\ran\right) - Y_i\right]\vX_i \in\mbR^{d_1\times d_2}.
}


Suppose that we have already calculated the estimator 
\eq{
\wh\vTheta\up{1}=\argmin\left\{\frac{1}{N_1}\calL\up{1}(\vTheta)+\lambda_1\|\vTheta\|_*\right\}
} 
based on $D_1$, which is the same as the offline estimator $\bar \vTheta\up{1}$ that minimizes the objective function \eqref{eqn:off}.
  Motivated by \cite{luo2023online}, to avoid revisiting $D_1$ when subsequent batches arrive, we approximate the batch-1 loss by a second-order Taylor expansion around $\vThetaBatch{1}$:
\aln{
\frac{1}{N_1}\calL\up{1}(\vTheta) \approx &\frac{1}{N_1}\Bigg\{\calL\up{1}(\vThetaBatch{1})+\lan \vS\up{1}\left(\wh\vTheta\up{1}\right), \vTheta-\vThetaBatch{1}\ran \nonumber\\
&+\frac{1}{2}\lan \vTheta-\vThetaBatch{1}, \bm \calI\up{1}(\vThetaBatch{1})\left[\vTheta-\vThetaBatch{1}\right]\ran\Bigg\}, \label{eqn:onlinefirst}
}
where 
\eq{
\bm \calI\up{1}(\vTheta)
=\sum_{(\vX_i,Y_i)\in D_1}
  \phi''\left(\lan\vTheta,\vX_i\ran\right) \vX_i\otimes \vX_i
   :  \mbR^{d_1\times d_2}\to\mbR^{d_1\times d_2} 
}
is the corresponding information operator. Here, for matrices $\vU,\vV\in \mbR^{d_1\times d_2}$, we define $\vU\otimes \vV$ as the linear map $(\vU\otimes \vV)[\vH]:=\lan \vV, \vH\ran \vU$ for $\vH \in \mbR^{d_1\times d_2}$. We note that in the approximate loss above, terms such as $\calL\up{1}(\vThetaBatch{1})$ and $\lan \vS\up{1}\left(\wh\vTheta\up{1}\right), \vThetaBatch{1}\ran$ could be removed since they do not depend on $\vTheta$.
Differentiating the above expression with respect to $\vTheta$ yields the corresponding first-order approximation of the batch-1 score:
\eq{
\vS\up{1}(\vTheta)\approx \vS\up{1}\left(\wh\vTheta\up{1}\right)
 + 
\bm \calI\up{1}\left(\wh\vTheta\up{1}\right)\left[\vTheta-\wh\vTheta\up{1}\right].
}

In general, for any $b\ge 2$, using the above approximation for the loss associated with the previous $b-1$ batches, while using the exact loss for the current batch, we can define the online estimator as 
\aln{
\vThetaBatch{b}:=\argmin_{\vTheta \in \mbR^{d_1\times d_2}}\Bigg\{\frac{1}{N_b}\Bigg[&\calL\up{b}(\vTheta)+\lan \sum_{j=1}^{b-1}\vS\up{j}(\vThetaBatch{j}),\vTheta \ran+\frac{1}{2}\sum_{j=1}^{b-1}\lan \vTheta-\vThetaBatch{j},
     \bm\calI\up{j}(\vThetaBatch{j})[\vTheta-\vThetaBatch{j}]\ran\Bigg] \nn \\
&+\lambda_b\|\vTheta\|_* \Bigg\},\label{eqn:online}
}

It is worth noting at this stage that our exact proposal for approximating the loss for previous batches is slightly different from that of \cite{luo2023online}. For example, when $b=2$, to approximate the batch-1 loss, they argue that in \eqref{eqn:onlinefirst}, the term $\vS\up{1}\left(\wh\vTheta\up{1}\right)$ is very small and thus suggest it can be removed, resulting in 
\al{
\frac{1}{N_1}\calL\up{1}(\vTheta) \approx &\frac{1}{N_1}\Bigg\{\calL\up{1}(\vThetaBatch{1}) 
+\frac{1}{2}\lan \vTheta-\vThetaBatch{1}, \bm \calI\up{1}(\vThetaBatch{1})\left[\vTheta-\vThetaBatch{1}\right]\ran\Bigg\}. 
}
Indeed, for the unpenalized estimator, we have $\vS\up{1}\left(\wh\vTheta\up{1}\right)=0$ and thus can be ignored. However, for the penalized estimator, the gradient is not zero and removing it may lead to increased error. In general, instead of using \eqref{eqn:online}, they use
 \aln{
\vThetaBatch{b}:=\argmin_{\vTheta \in \mbR^{d_1\times d_2}}\Bigg\{\frac{1}{N_b}\Bigg[&\calL\up{b}(\vTheta)+\frac{1}{2}\sum_{j=1}^{b-1}\lan \vTheta-\vThetaBatch{b-1},
     \bm\calI\up{j}(\vThetaBatch{j})[\vTheta-\vThetaBatch{b-1}]\ran\Bigg]  +\lambda_b\|\vTheta\|_* \Bigg\}.\label{eqn:onlineluo}
}
It can be shown by direct algebra that \eqref{eqn:online} and \eqref{eqn:onlineluo} are the same for the unpenalized case ($\lambda_j=0$ for all $j$). However, in the penalized case as we have here, we will theoretically show that our proposal can relax the  constraint of $b=o(\log N_b)$ in \cite{luo2023online}, and its better estimation accuracy is also confirmed in our numerical studies.

We note that for previous batches $j<b$, the computation of the online estimator \eqref{eqn:online} relies on the summary statistics $\sum_{j=1}^{b-1}\vS\up{j}(\vThetaBatch{j})$, $\sum_{j=1}^{b-1}\bm\calI\up{j}(\vThetaBatch{j})$, and $\sum_{j=1}^{b-1}\bm\calI\up{j}(\vThetaBatch{j})[\vThetaBatch{j}]$, all of which can be easily updated in an online manner. Unlike \cite{luo2023online}, which only requires $\sum_{j=1}^{b-1}\vS\up{j}(\vThetaBatch{j})$ and $\sum_{j=1}^{b-1}\bm\calI\up{j}(\vThetaBatch{j})$, our slightly modified method additionally needs $\sum_{j=1}^{b-1}\bm\calI\up{j}(\vThetaBatch{j})[\vThetaBatch{j}]$. However, this increases the storage cost only slightly.

In implementation, the minimization problem \eqref{eqn:online} can be solved via the proximal gradient algorithm, which carries out the following two steps iteratively, consisting of a gradient descent step and a soft thresholding step on the singular values.
More specifically, when the new data batch $D_b$ arrives, we iterate the following steps until convergence:
\begin{enumerate}[label=\textbf{Step \arabic*}]
\item (\textbf{Gradient descent}): Update $\vThetaBatch{b}$ through gradient descent   with learning rate $\eta$:
\eqn{
\vThetaBatch{b} \leftarrow \vThetaBatch{b}
-\frac{\eta}{N_b}\Bigg\{
\vS\up{b}(\vThetaBatch{b} )
+\sum_{j=1}^{b-1}\vS\up{j}(\vThetaBatch{j})
+\sum_{j=1}^{b-1}\bm{\calI}\up{j}(\vThetaBatch{j})[\vThetaBatch{b} -\vThetaBatch{j}]
\Bigg\}.
\label{eqn:step1}
}

\item (\textbf{Singular-value thresholding}):   Set
\eqn{
\vThetaBatch{b}\longleftarrow \mathrm{SVT}(\vThetaBatch{b}; \eta\lambda_b),
}
where the Singular Value Thresholding operator is $\mathrm{SVT}(\vZ; a):=\vU\diag\left((\sigma_i-a)_+\right)\vV\trans$ if $\vZ=\vU\diag(\sigma_i)\vV\trans$ is the SVD of $\vZ$, and $(\sigma_i-a)_+:=\max\{\sigma_i-a,0\}$.  
\end{enumerate}
The detailed algorithm is shown in Algorithm \ref{alg:online}.
 
{\teal 
\begin{algorithm}[!h]
\caption{Online nuclear-norm penalized Matrix-GLM. }
\label{alg:online}
\KwIn{
Batches $\{D_b\}_{b=1}^B$, $D_b=\{(\vX_i\up{b},Y_i\up{b})\}_{i=1}^{n_b}$; 
initial $\wh\vTheta\up{0}$; penalties $\{\lambda_b\}_{b=1}^B$; stepsizes $\eta$; 
summary statistics $\wt\vS\up{0}=\bm 0$, $\wt{\bm{\calI}}\up{0}=\bm 0$, $\wt{\bm{\calU}}\up{0}=\bm 0$.
}

\KwDef{
Batch score:
$\displaystyle \vS\up{b}(\vTheta)
=\sum_{i=1}^{n_b}\Big(\phi'(\lan\vTheta,\vX_i\up{b}\ran)-Y_{i}\up{b}\Big)\vX_i\up{b}$. \\
Batch information operator:
$\displaystyle \bm{\calI}\up{b}(\vTheta)
=\sum_{i=1}^{n_b}\phi''(\lan\vTheta,\vX_i\up{b}\ran) \vX_i\up{b}\otimes \vX_i\up{b}$.\\
Surrogate gradient on batch $b$: $\displaystyle
\wh\vG\up{b}(\vTheta)
=\frac{1}{N_b}\Big\{
\vS\up{b}(\vTheta)
+\wt\vS^{(b-1)}
+\wt{\bm{\calI}}^{(b-1)}[\vTheta]
-\wt{\bm{\calU}}^{(b-1)}
\Big\}$.
}

\For{$b=1,2,\dots,B$}{
  $\vTheta \leftarrow \wh\vTheta^{(b-1)}$; 
  \Repeat(\tcp*[f]{Inner proximal-gradient loop}){ 
  some convergence criterion is met}{
    $\vTheta \leftarrow \mathrm{SVT}\left(\vTheta-\eta\wh\vG\up{b}(\vTheta); \eta\lambda_b\right)$\;
  }
  $\wh\vTheta\up{b} \leftarrow \vTheta$\;

  \tcp{Update cumulative summaries for the next batch}
  $\wt\vS\up{b} \leftarrow \wt\vS^{(b-1)} + \vS\up{b}(\wh\vTheta\up{b})$\;
  $\wt{\bm{\calI}}\up{b} \leftarrow \wt{\bm{\calI}}^{(b-1)} + \bm{\calI}\up{b}(\wh\vTheta\up{b})$\;
  $\wt{\bm{\calU}}\up{b} \leftarrow \wt{\bm{\calU}}^{(b-1)} + \bm{\calI}\up{b}(\wh\vTheta\up{b})[\wh\vTheta\up{b}]$\;
}
\KwOut{$\wh\vTheta\up{b}, 1\le b\le B$}
\end{algorithm}
}

\subsection{Online debiased estimator}
We now develop online statistical inference for the linear functional
\eq{
\theta^*  =  \lan \vA,\vTheta^*\ran,
\qquad \vA\in\mbR^{d_1\times d_2},
}
where the test matrix $\vA\in\mbR^{d_1\times d_2}$ is chosen to target different properties of $\vTheta^*$.  Some examples include:
\begin{itemize}
  \item \textbf{Coordinate entry.}  Let $\vA=\vE_{ij}$ be the matrix with a single one in entry $(i,j)$ and zeros elsewhere.  Then
    \eq{
      \theta^*=\lan \vE_{ij}, \vTheta^*\ran = \vTheta^*_{ij},
    }
    so we are performing inference on the $(i,j)$-th entry of $\vTheta^*$.

  \item    \textbf{Average effect over a region.} Let $S\subseteq [d_1]\times [d_2]$ be a pre-specified index set and define
  \eq{
  \vA_{ij} = |S|^{-1}\mathbb{I}_{\{(i,j)\in S\}}, \quad \theta^*=\frac{1}{|S|}\sum_{(i,j)\in S}\vTheta^*_{ij},
  }
  This allows inference on the average signal over a given region of the matrix, for example, a region of interest in an image or a specific group of user-item pairs in recommendation systems.
  
    \item  \textbf{Prediction at a new covariate}  For a new, pre-specified matrix covariate $\vX_0 \in \mbR^{d_1\times  d_2}$, take $\vA = \vX_0$. Then 
    \eq{
    \theta^*=\lan\vX_0,\vTheta^*\ran.
    } The inference procedure therefore yields valid confidence intervals at the predictor matrix of interest.
\end{itemize}

In high-dimensional low-rank matrix problems, the nuclear norm penalty may introduce a bias that does not vanish asymptotically \citep{chen2021inference, xia2021statistical}. To address this issue, we develop an online debiasing procedure built on a calibration direction and batch-wise summary statistics. Define the population information operator
\eq{
\bm{\calI}(\vTheta)
:=\mbE \left[\phi''(\lan  \vTheta,\vX\ran ) (\vX\otimes \vX)\right].
}
Let the population calibration direction $\vH^*\in\mbR^{d_1\times d_2}$ be defined via
\eqn{\label{eqn:Hstar-def}
\bm{\calI}(\vTheta^*)[\vH^*]=\vA.
}
The aggregated empirical information operator is
\eq{
\frac{1}{N_b}\sum_{j=1}^b \bm{\calI}\up{j}(\vThetaBatch{j}),
\qquad
}
where
$\bm{\calI}\up{j}(\vTheta):=\sum_{i\in D_j}\phi''(\lan  \vTheta,\vX_i\ran ) (\vX_i\otimes \vX_i)$.
We estimate $\vH^*$ by solving the nuclear-norm penalized problem
\eqn{\label{eqn:calibration}
\wh\vH\up{b}
=\argmin_{\vH\in\mathbb R^{d_1\times d_2}}
\bigg\{\frac12\lan \vH, \Big(\frac{1}{N_b}\sum_{j=1}^b \bm{\calI}\up{j}(\vThetaBatch{j})\Big)[\vH]\ran-\lan \vA,\vH\ran+\gamma_b\|\vH\|_*\bigg\}.
}

\begin{rmk}
An alternative estimator of $\vH^*$ would be found via a Dantzig-type program (see, e.g., \cite{candes2011tight}), which in our matrix setting can be formulated as
\eqn{\label{eqn:calibration-ideal}
\wh\vH\up{b}
\in\argmin_{\vH\in\mathbb R^{d_1\times d_2}} \|\vH\|_*
\quad\text{s.t.}\quad
\left\|\left(\frac{1}{N_b}\sum_{j=1}^b \bm{\calI}\up{j}(\vThetaBatch{j})\right)[\vH]-\vA\right\|_{op}\le \gamma_b .
}
However, solving \eqref{eqn:calibration-ideal} looks more formidable and we are not able to find any well-known and easily implemented algorithm in the current matrix setting. 
\end{rmk}

Upon the arrival of the $b$-th batch $D_b$, we define the online debiased estimator for the linear functional $\theta^*$ as 
\aln{\label{eqn:debias-est}
\wh\theta\up{b}_{\mathrm{on}}:=\lan \vA, \vThetaBatch{b}\ran
 -\frac{1}{N_b} 
\lan \wh \vH\up{b}, \sum_{j=1}^{b}\vS\up{j}(\vThetaBatch{j})+\sum_{j=1}^{b} \bm{\calI}\up{j} \big(\vThetaBatch{j}\big)\left[\vThetaBatch{b}-\vThetaBatch{j}\right]
\ran.
}
Here, $\wh\theta\up{b}_{\mathrm{on}}$ is built on the online low-rank estimator $\vThetaBatch{b}$ in \eqref{eqn:online} and adds two ingredients: a debiasing score term and an online error-correction term. The first inner product with $\sum_{j=1}^{b}\vS\up{j}(\vThetaBatch{j})$ is the debiasing term that mirrors the offline GLM construction of \citet{van2014asymptotically}: it removes the first-order shrinkage bias induced by the nuclear norm penalty and restores a linear expansion. However, unlike the offline setting, these scores are evaluated at $\vThetaBatch{j}$ rather than the current estimate $\vThetaBatch{b}$. This discrepancy accumulates over batches. The second inner product with
\eq{
\frac{1}{N_b}\sum_{j=1}^{b}\calI\up{j}(\vThetaBatch{j})\big[\vThetaBatch{j}-\vThetaBatch{b}\big]
}
is precisely an \emph{online error correction} that compensates for this mismatch: it transports historical batchwise scores to the current estimate $\vThetaBatch{b}$ using the accumulated (estimated) information operators. In combination, these two terms yield a one-step estimator that is asymptotically linear, enabling inference in the streaming regime. In the next section, we will show $\wh\theta\up{b}_{\mathrm{on}}$ is asymptotically normal.

\section{Theoretical properties}\label{sec:theory}
In order to derive high-dimensional oracle bounds for the estimator in~\eqref{eqn:online},
we follow the framework of \citet{negahban2012unified} and rely on the
decomposability of the nuclear-norm regularizer with respect to model
subspaces induced by the low-rank structure of the true parameter. 
Assume the true matrix parameter $\vTheta^*$ has rank bounded by $r^*\le\min\{d_1,d_2\}$. We are typically interested in the low-rank scenario where $r^*$ is much smaller than $\min\{d_1,d_2\}$. Let
$\vU\subset\mbR^{d_1}$ and $\vV\subset\mbR^{d_2}$ be the $r^*$-dimensional
subspaces spanned by the left and right singular vectors of $\vTheta^*$ associated with nonzero singular values,
respectively. We define the subspace $\calM$, a larger subspace $\ol{\calM}$, and its orthogonal complement by 
\al{
\calM
&:= \left\{\vA\in\mbR^{d_1\times d_2}:
\mathrm{row}(\vA)\subseteq \vV,\
\mathrm{col}(\vA)\subseteq \vU \right\},\\
\ol{\calM}
&:= \left\{\vA\in\mbR^{d_1\times d_2}:
(\mbI_{d_1}-\calP_{\vU}) \vA (\mbI_{d_2}-\calP_{\vV})=\bm{0}\right\},\\
\ol{\calM}^{\perp}
&:= \left\{\vA\in\mbR^{d_1\times d_2}:
\mathrm{row}(\vA)\subseteq \vV^\perp,\
\mathrm{col}(\vA)\subseteq \vU^\perp \right\},
}
where $\mathrm{row}(\vA)$ and $\mathrm{col}(\vA)$ denote the row and column
spaces of $\vA$, and $\calP_{\vU}$ and $\calP_{\vV}$ are the orthogonal projections
onto $\vU$ and $\vV$, respectively. It is well known (see, e.g.,
\citet{negahban2012unified}) that the nuclear norm
 is decomposable with respect to the pair
$(\calM,\ol{\calM}^{\perp})$, i.e.,
\eq{
\|\vA_1+\vA_2\|_*=\|\vA_1\|_*+\|\vA_2\|_*
\qquad \text{for all } \vA_1\in \calM,\ \vA_2\in \ol{\calM}^{\perp}.
}

Let $\calP_{\ol\calM}$ and $\calP_{\ol{\calM}^\perp}$ be the orthogonal projections onto $\ol\calM$ and $\ol{\calM}^\perp$, respectively, and for any
$\vDelta\in\mbR^{d_1\times d_2}$, we introduce the restricted cone 
\eqn{\label{eqn:cone}
\calC := \left\{\vDelta\in\mbR^{d_1\times d_2}: \|\calP_{\ol{\calM}^\perp}\vDelta\|_* \le 3 \|\calP_{\ol\calM}\vDelta\|_* \right\},
}
which plays an important role in technical analysis and, in particular, we will later show that the estimation error matrix $\vThetaBatch{j}-\vTheta^*$ belongs to $\calC$ with high probability.

 Recall that for each batch $D_j$,  the empirical Fisher-information operator at $\vTheta$ is
\eq{
\frac{1}{n_j}{\bm{\calI}}\up{j}(\vTheta)
:= \frac{1}{n_j}\sum_{(\vX_i,Y_i)\in D_j}
\phi''\big(\lan\vTheta,\vX_i\ran\big)(\vX_i\otimes \vX_i),
}
for $j=1,\ldots, b,$ and the population information operator is $\bm{\calI}(\vTheta)=\mbE \left[\phi'' \big(\lan \vTheta,\vX\ran\big) (\vX\otimes \vX)\right]$.

To derive the error bound of the online estimators $\vThetaBatch{b}$ in \eqref{eqn:online}, the following assumptions are needed. 
\begin{assumption}\label{ass:design-noise}
  The vectorized design matrix $\vecop(\vX)\in\mathbb{R}^{d_1d_2}$ is sub-Gaussian with sub-Gaussian parameter $\sigma_X$ ($\sigma_X$ considered a constant). 
  In addition, letting $\vSigma:=\mbE[\vecop(\vX)\vecop(\vX)\trans ]$, we assume $ \vSigma \succeq k_1 I_{d_1d_2} $ for some $k_1>0$. Let $\varepsilon_i=\phi'(\lan \vTheta^*,\vX_i\ran)-Y_i$.  We assume $\mbE[\varepsilon_i\mid \vX_i]=0$ a.s., and that $\varepsilon_i$ is sub-exponential conditional on $\vX_i$ with parameter $\nu>0$ (a constant). More specifically, this means that for all $\lambda$ satisfying $|\lambda|<1/\nu$, $\mbE \left[\exp(\lambda \varepsilon_i)\mid \vX_i\right]
\le \exp \left(\frac{\lambda^2\nu^2}{2}\right)$ a.s.. Finally, the true parameter $\|\vTheta^*\|_F\le C$ for some constant $C>0$.
 
\end{assumption}

\begin{assumption}\label{ass:smooth}
The functions $\phi''$ and $\phi'''$ are bounded by a constant $L_\phi>0$. Also, on any fixed compact interval, $\phi''$ is bounded away from zero, that is, for any constant $K>0$, $\inf_{|x|\le K}\phi''(x)\ge m$ for some constant $m>0$ that depends on $K$.
\end{assumption} 

 In Assumption \ref{ass:design-noise}, light-tailedness of predictor and noise distributions are often assumed in the high-dimensional statistical estimation literature. For logistic regression, $\varepsilon_i$ is bounded and thus the sub-exponential condition is trivially satisfied. Assumption \ref{ass:smooth} is trivially satisfied for both least squares regression and logistic regression. Although it may not hold for some other types of GLM, it makes theoretical derivations less tedious and also often assumed in the literature. The assumption could be relaxed with lengthier arguments in the proof.

In the following, $C$ denotes a generic positive constant whose value may change even on the same line.
\begin{theorem}\label{th:th01}
 Suppose Assumptions \ref{ass:design-noise} and \ref{ass:smooth} hold. Let $\vThetaBatch{j}$ be the online nuclear-norm penalized estimator at batch $j$
defined in \eqref{eqn:online} with tuning parameter $\lambda_j$ satisfying
\eq{
\lambda_j=C \sqrt{\frac{d_1+d_2+\log N_j}{N_j}}
}
for a sufficiently large constant $C>0$.
If 
\al{
&n_j\gtrsim (r^*)^2(d_1+d_2+\log n_j)^2,\; j\le b,\\
&\frac{r^*(d_1+d_2+\log N_j)(1+\log(N_j/N_1))}{\sqrt{N_j}}=o(1),\; 2\le j\le b,
}
then with probability at least $1-\sum_{j=1}^{b} e^{-C(d_1+d_2+\log n_j)}$, 
\eq{
\|\vThetaBatch{j}-\vTheta^*\|_F \le C\sqrt{r^*}\lambda_j,\qquad \|\vThetaBatch{j}-\vTheta^*\|_* \le Cr^*\lambda_j,\qquad \forall j\le b.
}

\end{theorem}

To establish the error bounds for the online calibration direction in Theorem \ref{th:th02}, we assume $r_H:=\mathrm{rank}(\vH^*)$ and define the $r_H$-dimensional subspaces $\vU_H\subset \mbR^{d_1}, \vV_H \subset \mbR^{d_2}$ spanned by the left and right singular vectors of $\vH^*$ associated with the nonzero singular values, respectively, and 
\al{
\calM_H
&:= \left\{\vA\in\mbR^{d_1\times d_2}:
\mathrm{row}(\vA)\subseteq \vV_H,\
\mathrm{col}(\vA)\subseteq \vU_H \right\},\\
\ol\calM_H
&:= \left\{\vA\in\mbR^{d_1\times d_2}:
(\mbI_{d_1}-\calP_{\vU_H}) \vA (\mbI_{d_2}-\calP_{\vV_H})=\bm{0}\right\},\\
\ol \calM_H^{\perp}
&:= \left\{\vA\in\mbR^{d_1\times d_2}:
\mathrm{row}(\vA)\subseteq \vV_H^\perp,\
\mathrm{col}(\vA)\subseteq \vU_H^\perp \right\}.
}
Let $\calP_{\ol \calM_H}$ and $\calP_{\ol \calM_H^\perp}$ denote the orthogonal projections onto $\ol \calM_H$ and $\ol \calM_H^\perp$, respectively. We further define the low-rank cone associated with $\vH^*$ as
\eqn{\label{eqn:cone_H}
\calC_H:=\left\{\vDelta\in \mbR^{d_1\times d_2}: \|\calP_{\ol \calM_H^\perp} \vDelta\|_* \le 3\|\calP_{\ol \calM_H}\vDelta\|_*\right\}.
}

\begin{theorem}\label{th:th02}
Assume the assumptions and result for Theorem \ref{th:th01} hold. 
Let $\vH^*$ be the target calibration direction defined in \eqref{eqn:Hstar-def} and its estimator $\wh\vH\up{b}$ as defined in \eqref{eqn:calibration}. 
Also assume that $n_j\gtrsim r_H^2(d_1+d_2+\log n_j)^2$, $j\le b$. 
Choose the tuning parameter $\gamma_b$ in  \eqref{eqn:calibration} as
\al{
\gamma_b=C \|\vH^*\|_F \sqrt{\frac{r^*\log N_b}{N_b}}(d_1+d_2+\log N_b)
}
for a sufficiently large $C$.
Then with probability at least $1-be^{-C\log N_b}-\sum_{j=1}^be^{-C(d_1+d_2+\log n_j)}$,
\eq{
\|\wh\vH\up{b}-\vH^*\|_F\lesssim \sqrt{r_H}\gamma_b,
\qquad
\|\wh\vH\up{b}-\vH^*\|_*
\lesssim {r_H}\gamma_b.
}
\end{theorem}

We can then establish the asymptotic normality of the online debiased estimator \eqref{eqn:debias-est}.

\begin{theorem}\label{th:th03}
Let $\theta^*:=\lan \vA,\vTheta^*\ran$, and
let $\wh\theta\up{b}_{\mathrm{on}}$ be the online debiased estimator defined in
\eqref{eqn:debias-est}, constructed from the online nuclear-norm estimator
$\vThetaBatch{b}$ in \eqref{eqn:online} and the calibration direction $\wh\vH\up{b}$
in \eqref{eqn:calibration}.
Suppose the assumptions of Theorem \ref{th:th01} and Theorem \ref{th:th02} hold, $\sum_{j=1}^be^{-C(d_1+d_2+\log n_j)}=o(1)$, and $\|\vH^*\|_F$ and $\|\vA\|_F$ are bounded by a constant.
Assume also that
\al{
&\sqrt{N_b} \max\{r^*,r_H\}\gamma_b\lambda_b =o(1),\\
&\left(\|\vH^*\|_F\sqrt{\log N_b}+r_H\gamma_b\sqrt{d_1+d_2+\log N_b}\right)(d_1+d_2+\log N_b)r^*\frac{1+\log (N_b/N_1)}{\sqrt{N_b}}=o(1),
}
and
\eq{
\nu^*
:=
\mbE\left[
\phi''\big(\lan\vTheta^*,\vX\ran\big) 
\lan \vH^*,\vX\ran^2
\right].
}
is bounded away from zero and infinity.
Then, as $N_b\to\infty$,
\eq{
\sqrt{\frac{N_b}{\nu^*}}\big(\wh\theta\up{b}_{\mathrm{on}}-\theta^*\big)
 \stackrel{d}{\Rightarrow} \calN(0,1),
}
where $\stackrel{d}{\Rightarrow}$ denotes the convergence in distribution. Moreover, $\nu^*$ above can be replaced by its estimator
\eq{
\wh\nu_b
:=
\lan \wh\vH\up{b},\left(\frac{1}{N_b}\sum_{j=1}^b {\bm{\calI}}\up{j}(\vThetaBatch{j})\right)[\wh\vH\up{b}]\ran.
}
\end{theorem}

Based on the above result, letting $z_{1-\alpha/2}$ be the $(1-\alpha/2)$ quantile of $\calN(0,1)$, an asymptotic $(1-\alpha)$ two-sided confidence interval for $\theta^*=\lan \vA, \vTheta^*\ran$ can be constructed as
\eq{
\mathrm{CI}_{1-\alpha}=\left[\wh\theta\up{b}_{\mathrm{on}}-z_{1-\alpha/2}\sqrt{\wh\nu_b/N_b},\ \wh\theta\up{b}_{\mathrm{on}}+z_{1-\alpha/2}\sqrt{\wh\nu_b/N_b} \right].
}

\section{Simulation studies}\label{simu}


We consider two specific  cases: least squares regression and logistic regression. The objective is to perform both estimation and inference as data batches arrive sequentially.
  The regularization parameter $\lambda$ is selected via the ``rolling-original-recalibration'' procedure as in \cite{luo2023online}. All results are reported based on 100 independent replications.
The following methods are compared:
\begin{itemize}
\item  Online1: our proposed online nuclear norm penalized estimator \eqref{eqn:online};
\item  Online2: the online nuclear norm penalized estimator \eqref{eqn:onlineluo}, adapting the method of \cite{luo2023online} to the matrix case;
\item Offline: the offline nuclear norm penalized estimator, serving as the benchmark.
\end{itemize}

\subsection{Performance for estimation}

In the first simulation example, we consider the trace regression model 
\begin{equation*}
y_i = \langle \vX_i, \vTheta^* \rangle + \varepsilon_i, \quad \varepsilon_i \sim \mathcal{N}(0, \sigma^2),
\end{equation*}
where the true parameter matrix $\vTheta^* \in \mathbb{R}^{d_1 \times d_2}$ is generated as a low-rank matrix with rank $r$. More specifically, following \cite{zhou2014regularized}, we generate  
$\vTheta^*=\vU\vV^\top$, where  $\vU \in \mathbb{R}^{d_1 \times r}$ and $\vV \in \mathbb{R}^{d_2 \times r}$ have entries independently drawn from $\mathcal{N}(0,1)$. 
The design matrix $\vX_i \in \mathbb{R}^{d_1 \times d_2}$ is generated with i.i.d. $\mathcal{N}(0,1)$ entries. The noise level is fixed at $\sigma = 1$. Performance is evaluated using the estimation error $\|\wh\vTheta - \vTheta^*\|_F$.

We first set $r = 2$, $n=100$, $d_2 = 8$ and consider different dimensions $d_1 \in \{5, 10, 15\}$. Then we fix $r = 2$, $d_1=10$, $d_2 = 8$ and consider different sample sizes $n\in \{110, 150, 200\}$.
From Tables \ref{t:ls_est_p}-\ref{t:ls_est_n}, we observe that the estimation errors of all estimators generally decrease as the number of data batches \( b \) increases from 1 to 10. The proposed method online1 outperforms online2 in estimation error as expected (in fact, for linear regression, online1 is exactly the same as offline in estimation).  In addition, the errors increase with the dimension and decrease with the sample size, which is consistent with our expectation.

In the second simulation example, we consider the logistic regression model. We generate data from the model
\[
P(y_i = 1 \mid \vX_i ) = \frac{\exp\big( \lan \vX_i , \vTheta^* \ran\big)}{1 + \exp\big(\lan \vX_i , \vTheta^* \ran\big)},
\]
\[
P(y_i  = 0 \mid \vX_i ) = 1 - P(y_i  = 1 \mid \vX_i ),
\]
where  $\vX_i$ and $\vTheta^*$ are generated in the same manner as described in the previous section.

We first set $r = 2$, $n=100$, $d_2 = 8$ and consider different dimensions $d_1 \in \{5, 10, 15\}$. Then we fix $r = 2$, $d_1=10$, $d_2 = 8$ and consider different sample sizes $n\in \{50, 80, 110\}$.
As shown in Tables \ref{t:log_est_p} and \ref{t:log_est_n}, the estimation errors of the online estimator decrease as the number of data batches \( b \) increases and the proposed method outperforms online2. As before, the errors increase with the dimension and decrease with the sample size.

\begin{table}[!ht]
\centering
\caption{Estimation performances comparison for least squares regression under different dimensions.}
\label{t:ls_est_p}
\vspace{1mm}
\renewcommand{\arraystretch}{1.0}  
\begin{tabular}{lccccccccccc}
\toprule
 & b & 1 & 2 & 3 & 4 & 5 & 6 & 7 & 8 & 9 & 10 \\
\midrule

\multirow{3}{*}{$d_1=5, d_2=8$} 

&Online1 &0.44 &0.30 &0.26 &0.19 &0.21 &0.21 &0.18 &0.18 &0.17 & 0.15\\
&Online2 &0.44 &0.32 &0.28 &0.21 &0.23 &0.23 &0.20 &0.20 &0.21 &0.19\\
&Offline &0.44 &0.30 &0.26 &0.19 &0.21 &0.21 &0.18 &0.18 &0.17 & 0.15 \\

\hline

\multirow{3}{*}{$d_1=10, d_2=8$} 

&Online1 &1.03 &0.54 &0.39 &0.30 &0.28 &0.28 &0.25 &0.24 &0.24 & 0.21\\
&Online2 &1.03 &0.56 &0.41 &0.31 &0.30 &0.29 &0.27 &0.26 &0.27 &0.26 \\
&Offline &1.03 &0.54 &0.39 &0.30 &0.28 &0.28 &0.25 &0.24 &0.24 & 0.21 \\

\hline

\multirow{3}{*}{$d_1=15, d_2=8$} 

&Online1 &1.67 &0.64 &0.53 &0.44 &0.42 &0.37 &0.33 &0.34 &0.31 & 0.27\\
&Online2 &1.67 &0.64 &0.56 &0.47 &0.45 &0.40 &0.37 &0.36 &0.33 &0.30 \\
&Offline &1.67 &0.64 &0.53 &0.44 &0.42 &0.37 &0.33 &0.34 &0.31 & 0.27 \\

\bottomrule
\end{tabular}
\end{table}

\begin{table}[!ht]
\centering
\caption{Estimation performances comparison for least squares regression under different sample sizes.}
\label{t:ls_est_n}
\vspace{1mm}
\renewcommand{\arraystretch}{1.0}  
\begin{tabular}{lcccccccccccccccc}
\toprule
 & b & 1 & 2 & 3 & 4 & 5 & 6 & 7 & 8 & 9 & 10 \\
\midrule

\multirow{3}{*}{$n=110$} 

&Online1 &0.92  &0.49 &0.35 &0.29 &0.27 &0.26 &0.23 &0.24 &0.21 &0.20\\
&Online2 &0.92  &0.53 &0.38 &0.31 &0.30 &0.28 &0.25 &0.27 &0.25 &0.26 \\
&Offline &0.92  &0.49 &0.35 &0.29 &0.27 &0.26 &0.23 &0.24 &0.21 & 0.20 \\

\hline

\multirow{3}{*}{$n=150$} 

&Online1 &0.65 &0.40 &0.30 &0.28 &0.24 &0.23  &0.20  &0.19 &0.20 &0.19  \\
&Online2 &0.65 &0.41 &0.31 &0.30 &0.26 &0.25  &0.23  &0.22 &0.24 &0.22   \\
&Offline &0.65 &0.40 &0.30 &0.28 &0.24 &0.23  &0.20  &0.19 &0.20 &0.19  \\

\hline

\multirow{3}{*}{$n=200$} 

&Online1 &0.54 &0.30 &0.28 &0.23 &0.21 &0.19 &0.19 &0.18 &0.17 &0.16\\
&Online2 &0.54 &0.31 &0.29 &0.25 &0.22 &0.20 &0.22 &0.21 &0.20 &0.19 \\
&Offline &0.54 &0.30 &0.28 &0.23 &0.21 &0.19 &0.19 &0.18 &0.17 &0.16 \\

\bottomrule
\end{tabular}
\end{table}

\begin{table}[!ht]
\centering
\caption{Estimation performances comparison for logistic regression under different dimensions.}
\label{t:log_est_p}
\vspace{1mm}
\renewcommand{\arraystretch}{1.0}  
\begin{tabular}{lcccccccccccccccc}
\toprule
 & b & 1 & 2 & 3 & 4 & 5 & 6 & 7 & 8 & 9 & 10 \\
\midrule

 \multirow{3}{*}{$d_1=5, d_2=8$} 
 & Online1 &2.67 &1.20 &0.99 &0.83 &0.68 &0.80 &0.65 &0.56 &0.54 &0.55 \\
 & Online2 &2.67 &1.31 &1.00 &0.86 &0.72 &0.74 &0.68 &0.60 &0.57 &0.58  \\
 & Offline &2.67 &1.14 &0.97 &0.80 &0.65 &0.62 &0.59 &0.51 &0.48 &0.49 \\

\hline

 \multirow{3}{*}{$d_1=10, d_2=8$} 
 & Online1 &3.73 &2.78 &2.02 & 2.01 &1.89 &1.83 &1.67 &1.36 &1.41 &1.32 \\
 & Online2 &3.73 &2.86 &2.14 &2.15 &2.08 &1.92 &1.79 &1.59 &1.53 &1.38  \\
 & Offline &3.73 &2.78 &2.01 &1.98 &1.83 &1.77 &1.63 &1.36 &1.35 &1.20 \\

\hline

 \multirow{3}{*}{$d_1=15, d_2=8$} 
 & Online1  &4.71  &3.32 &3.03 &2.35 &2.13 &1.71 &1.70 &1.64  &1.52  &1.57 \\
 & Online2  &4.71  &3.41 &2.79 &2.69 &2.45 &2.00 &1.99 &1.91  &1.78  &1.84 \\
 & Offline  &4.71  &3.24 &2.75 &2.34 &2.02 &1.69 &1.57 &1.49  &1.33  &1.35 \\

\bottomrule
\end{tabular}
\end{table}

\begin{table}[!ht]
\centering
\caption{Estimation performances comparison for logistic regression under different sample sizes.}
\label{t:log_est_n}
\vspace{1mm}
\renewcommand{\arraystretch}{1.0}  
\begin{tabular}{lcccccccccccccccc}
\toprule
 & b & 1 & 2 & 3 & 4 & 5 & 6 & 7 & 8 & 9 & 10 \\
\midrule

 \multirow{3}{*}{$n=50$} 
 & Online1 &5.12 &4.39 &3.79 &3.48 &3.22 &2.95 &2.94 &3.00 &2.83 &2.55   \\
 & Online2 &5.12 &4.50 &3.95 &3.81 &3.62 &3.58 &3.53 &3.51  &3.54 &2.66   \\
 & Offline &5.12 &4.12 &3.58 &3.44 &3.06 &2.85 & 2.89 &2.78 &2.82 &2.53   \\

\hline

 \multirow{3}{*}{$n=80$} 
 & Online1 &4.24 &3.83 &3.34 &2.88   &2.88 &2.61 &2.56 &2.23 &1.91 &1.47  \\
 & Online2 &4.24 &3.86 &3.58 &3.49   &3.49 &3.43 &3.37 &2.94 &2.45 &1.54  \\
 & Offline &4.24 &3.53 &3.29 &2.69  &2.69 &2.54 &2.33 &2.12 &1.78 &1.47  \\

\hline

 \multirow{3}{*}{$n=110$} 
 & Online1 &3.73 &2.78 &2.02 & 2.01 &1.89 &1.83 &1.67 &1.36 &1.41 &1.32 \\
 & Online2 &3.73 &2.86 &2.14 &2.15 &2.08 &1.92 &1.79 &1.59 &1.53 &1.38  \\
 & Offline &3.73 &2.78 &2.01 &1.98 &1.83 &1.77 &1.63 &1.36 &1.35 &1.20 \\

\bottomrule
\end{tabular}
\end{table}

\subsection{Performance for inference}
In this section, we evaluate the inference performance of the proposed method, using the settings before with $r = 2$, $n=100$, $d_1=10, d_2 = 8$.  We record the averaged coverage probability (ACP), and averaged length (ACL) of the 90\% ($\alpha=0.1$) and 95\% ($\alpha=0.05$) confidence intervals.  For the inference procedure, we use $\vA=\vE_{45}$ and compare the proposed method with the offline benchmark.  The results for least squares regression and logistic regression are summarized in Table  \ref{t:ls_ci}  and Table \ref{t:log2_ci}, respectively.
From the tables, we see that the coverage probabilities are reasonable and the average lengths of the 90\% and 95\% confidence intervals decrease as the number of batches increase. 

\begin{table}[!h]
\centering
\caption{Inference performances comparison for least squares regression.}
\label{t:ls_ci}
\vspace{1mm}
\renewcommand{\arraystretch}{1.0}  
\begin{tabular}{lcccccccccccccccc}
\toprule
 & b & 1 & 2 & 3 & 4 & 5 & 6 & 7 & 8 & 9 & 10 \\
\midrule

 \multirow{2}{*}{ACP$_{\alpha=0.1}$} 
 & Proposed &0.86  &0.87  &0.84  &0.82 &0.79 &0.80 &0.80 &0.81 &0.79 &0.80 \\
 & Offline &0.91 &0.90 & 0.95 &0.88 &0.83 &0.82 &0.84 & 0.83  &0.87 &0.88 \\

  \multirow{2}{*}{ACL$_{\alpha=0.1}$} 
 & Proposed &1.06 &0.75 &0.54 &0.43 &0.37 &0.33 &0.29 &0.27 &0.25 & 0.24\\
 & Offline  &0.68 &0.29 &0.22 &0.17 &0.16 &0.14 &0.13 &0.12 &0.11 &0.10 \\

\hline

 \multirow{2}{*}{ACP$_{\alpha=0.05}$} 
 & Proposed&0.90 &0.90 &0.86 &0.91 &0.87 &0.87 &0.85 &0.90 &0.90 &0.90 \\
 & Offline &0.90 & 0.95 & 0.96 & 0.91 &0.89 & 0.90 &0.88 &0.91 &0.90 & 0.93\\

  \multirow{2}{*}{ACL$_{\alpha=0.05}$} 
 &Proposed &1.00 &0.89 &0.64 &0.52 &0.44 &0.39 &0.35 &0.33 &0.30 &0.28 \\
 & Offline &0.67 & 0.31 & 0.23 & 0.20 &0.18 &0.16 &0.15 & 0.13& 0.13& 0.12\\

\bottomrule
\end{tabular}
\end{table}

\begin{table}[!h]
\centering
\caption{Inference performances comparison for logistic regression.}
\label{t:log2_ci}
\vspace{1mm}
\renewcommand{\arraystretch}{1.0}  
\begin{tabular}{lcccccccccccccccc}
\toprule
 & b & 1 & 2 & 3 & 4 & 5 & 6 & 7 & 8 & 9 & 10 \\
\midrule

 \multirow{2}{*}{ACP$_{\alpha=0.1}$} 
 & Proposed &0.94 &0.82 &0.81 &0.77 &0.79 &0.82 &0.80 &0.81 &0.83 &0.86 \\
 & Offline &0.95 & 0.86& 0.83&0.76 &0.81 &0.87 &0.86 &0.89 & 0.89&0.89 \\

  \multirow{2}{*}{ACL$_{\alpha=0.1}$} 
 & Proposed &1.53 &0.84&0.60 &0.48 &0.41 &0.36 &0.33 &0.30 &0.28 & 0.26\\
 & Offline &1.83 & 1.25& 0.79& 0.61& 0.51& 0.44&0.40 &0.37 & 0.34& 0.32\\

\hline

 \multirow{2}{*}{ACP$_{\alpha=0.05}$} 
 & Proposed &0.85 &0.84 &0.82 &0.79 &0.80 &0.82 &0.81 & 0.84 & 0.85  &0.87 \\
 & Offline & 0.98&0.88 &0.86 &0.79 &0.84 &0.88 &0.89 &0.92 &0.90 & 0.94\\

  \multirow{2}{*}{ACL$_{\alpha=0.05}$} 
 & Proposed &1.22 &0.84 &0.60 &0.49 &0.42&0.37 &0.33 &0.30 &0.28 &0.26 \\
 & Offline &2.18 &1.14 &0.76 & 0.60&0.51 &0.46 &0.41 &0.38 &0.36 & 0.34\\

\bottomrule
\end{tabular}
\end{table}

\section{An application to Bike Sharing Data}\label{real}

In this section, we illustrate the online inference method on the bike sharing data. The dataset contains hourly counts of rented bikes in the Capital Bike Share system in Washington, D.C., spanning from January 2011 to December 2012, along with seasonal and meteorological information, publicly available at \url{http://capitalbikeshare.com/system-data}. As bicycle sharing systems increasingly become a vital component of urban transportation, offering benefits such as reduced energy consumption, improved environmental quality, and enhanced public health, accurately predicting bike rental demand is of significant interest. The predictors used are the weather conditions, including weather type (e.g., sunny, mist, or others), temperature, humidity, and wind speed, all recorded on a daily basis across 24 hours. In preprocessing, we remove observations with missing values and standardize all variables to the range $[0,1]$.

\begin{figure}[!h]
\centering
\includegraphics[height=1.9in]{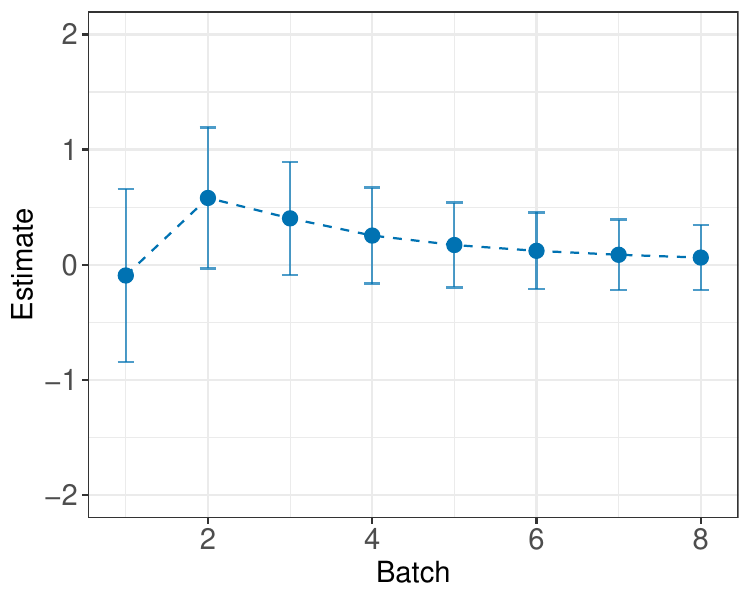} 
\includegraphics[height=1.9in]{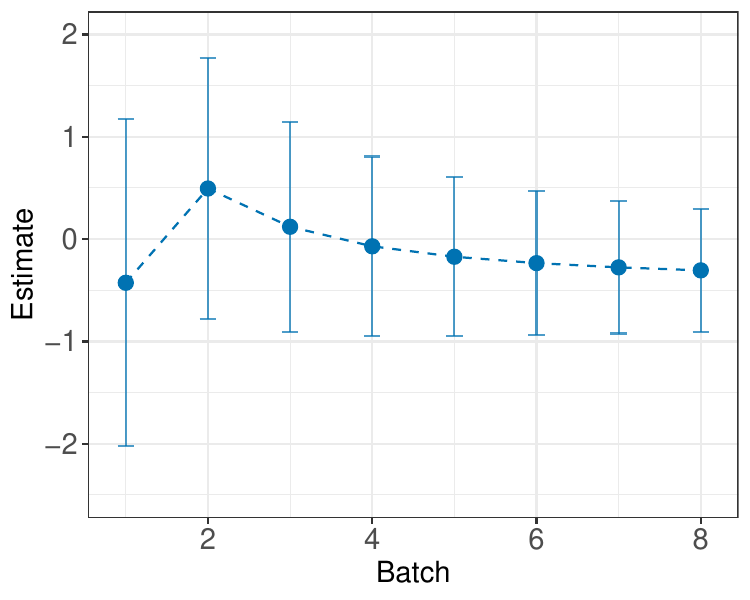} 
\caption{Plot of the debiased estimate and  95\%  confidence intervals of $\theta^*$ for sunny (left panel) and mist (right panel) weather types. }
\label{fig:real}
\end{figure}

We fit a logistic regression model where the binary response variable $y_i$  indicates whether the daily mean casual bike rental count exceeds the overall average (coded as 1 if above, and 0 otherwise). The predictors are organized as matrix-valued covariates $\vX_i \in \mathbb{R}^{24\times 5}$, representing hourly weather measurements across four weather-related variables, after using two variables to code the 3 values of the weather type. The data are divided into 8 batches according to seasons, with $n_j = 85$ observations per batch. 
We consider $\theta^*=\lan \vX_0,\vTheta^*\ran$, where the weather type in $\vX_0$ is set as sunny for all 24 hours or mist for all 24 hours, while the remaining weather variables are fixed at their respective mean values in the dataset. 
Hence, $\theta^*$ corresponds to the linear predictor in sunny and mist weather, respectively. The results for $\alpha=0.05$ are shown in  Figure \ref{fig:real}. It can be observed that the interval width decreases as the number of batches increases. For the weather type sunny, the point estimates are mostly positive, while for the weather type mist, the point estimates are mostly negative. The results also suggest that more data need to be collected if one wants to detect a statistically significant difference between the two estimates under the two weather types significant.

\addtolength{\textheight}{-.2in}%

\section{Conclusion}\label{sec-conc}
In this paper, we have developed an online inference framework for generalized high-dimensional trace regression under a batchwise streaming setting. Our approach combines an online nuclear-norm penalized estimator based on quadratic surrogates with an online debiasing step that constructs a calibration direction using only batchwise summary statistics. We established nonasymptotic error bounds for both the online low-rank estimator and the calibration direction, and proved asymptotic normality of the resulting debiased estimator, enabling valid confidence intervals for generic linear functionals. A key theoretical contribution is that our method allows the number of batches to grow with the cumulative sample size under mild scaling conditions, addressing a limitation of existing renewable methods for high-dimensional penalized models. Numerical studies demonstrated the effectiveness of the proposed method in terms of both estimation accuracy and inferential performance.
Several promising directions warrant further investigation. For example, extending the framework to accommodate time-varying coefficient matrices or non-stationary streaming environments would broaden its applicability. Incorporating more general structured regularizations, such as sparse-plus-low-rank or other composite penalties, could handle richer data patterns.




\bibliography{online,streaming}

\clearpage

\appendix



\phantomsection\label{supplementary-material}
\bigskip

\begin{center}

{\Large\bf Supplementary material to ``Online inference of generalized high-dimensional trace regression with streaming data"}

\end{center}

In this supplementary material,  we provide the proofs of the main theorems in Section \ref{app:main}, while the proofs of all lemmas are collected in Section \ref{app:lemma}. Throughout the proofs, $C$ denotes a generic positive constant whose value may change even on the same line.

\section{Proof of main results}	\label{app:main}

\begin{proof}[\textbf{Proof of Theorem~\ref{th:th01}}]
We prove the result by induction on the batch index $b$. The proof is split into three steps.

\medskip\noindent
\textbf{Step 1 (Consider base case $b=1$).}

 When $b=1$, the online estimator \eqref{eqn:online} reduces to the offline
nuclear-norm penalized generalized trace regression estimator based only on $D_1$:
\eqn{\label{eqn:pr1.01}
\wh\vTheta^{(1)}
=\argmin_{\vTheta\in\mathbb R^{d_1\times d_2}}
\Big\{\frac1{N_1}\calL^{(1)}(\vTheta)+\lambda_1\|\vTheta\|_*\Big\}.
} 
We follow the proof strategy of \cite{negahban11}. For brevity, write $\calL(\vTheta):=\calL\up{1}(\vTheta)$, $\wh\vTheta:=\vThetaBatch{1}$ and $\lambda:=\lambda_1$. Let $\wh\vDelta:=\wh\vTheta-\vTheta^*$. By the optimality of $\wh\vTheta$, 
\eq{
\frac{1}{N_1}\calL(\vTheta^*+\wh\vDelta)-\frac{1}{N_1}\calL(\vTheta^*)\le \lambda(\|\vTheta^*\|_*-\|\vTheta^*+\wh\vDelta\|_*).
}
By the convexity of $\calL$, 
\eq{
\frac{1}{N_1}\calL(\vTheta^*+\wh\vDelta)-\frac{1}{N_1}\calL(\vTheta^*) \ge \frac{1}{N_1}\lan \nabla \calL(\vTheta^*), \wh\vDelta\ran \ge - \|\frac{1}{N_1}\nabla \calL(\vTheta^*)\|_{op}\|\wh\vDelta\|_*\ge -\frac{\lambda}{2}\|\wh\vDelta\|_*,
}
when $\lambda \ge 2\|\frac{1}{N_1}\nabla \calL(\vTheta^*)\|_{op}=2\|N_1^{-1}\sum_{i=1}^{N_1}(\phi'(\lan \vX_i,\vTheta^*\ran)-Y_i)\vX_i\|_{op}$ (this will be shown to hold in Step 3 below). Therefore, the above two inequalities combined give
\eqn{\label{eqn:th1.01}
-\frac{\lambda}{2}\|\wh\vDelta\|_* \le \lambda(\|\vTheta^*\|_*-\|\vTheta^*+\wh\vDelta\|_*).
}
By the triangle inequality, we have
\eq{
\|\vTheta^*+\wh\vDelta\|_*=\|\vTheta^*+\calP_{\ol\calM}\wh\vDelta+\calP_{\ol\calM^\perp}\wh\vDelta\|_*\ge \|\vTheta^*+\calP_{\ol\calM^\perp}\wh\vDelta\|_*-\|\calP_{\ol\calM}\wh\vDelta\|_*.
}
Since $\vTheta^*\in \calM$ and $\calP_{\ol\calM^\perp}\vDelta \in \ol\calM^\perp$, the decomposability implies that $\|\vTheta^*+\calP_{\ol\calM^\perp}\wh\vDelta\|_*=\|\vTheta^*\|_*+\|\calP_{\ol\calM^\perp}\wh\vDelta\|_*$. This implies
\eq{
\|\vTheta^*\|_*-\|\vTheta^*+\wh\vDelta\|_*\le \|\calP_{\ol\calM}\wh\vDelta\|_*-\|\calP_{\ol{\calM}^\perp}\wh\vDelta\|_*.
}
Furthermore, using $\|\wh\vDelta\|_*\le \|\calP_{\ol\calM}\wh\vDelta\|_*+\|\calP_{\ol{\calM}^\perp}\wh\vDelta\|_*$ together with the inequality above in  \eqref{eqn:th1.01}, we get
\eq{
\|\calP_{\ol{\calM}^\perp}\wh\vDelta\|_* \le 3\|\calP_{\ol\calM}\wh\vDelta\|_*,
}
that is, $\wh\vDelta \in \calC$. 

Then, define for some $\tau'$ whose value is to be specified later,
\eq{
\zeta:=\min\left\{1,\frac{\tau'}{\|\wh\vDelta\|_F}\right\}, \qquad \wh\vDelta_\zeta:=\zeta \wh\vDelta.
}
By construction $\wh\vDelta_\zeta\in \calC$ since $\calC$ is a cone and $\|\wh\vDelta_\zeta\|_F\le \tau'$. For any $\vDelta\in \mbR^{d_1\times d_2}$, define the symmetric Bregman divergence
\eq{
D_{\calL}(\vTheta^*+\vDelta,\vTheta^*):=\frac{1}{N_1}\lan \nabla\calL(\vTheta^*+\vDelta)-\nabla \calL(\vTheta^*),\vDelta\ran =\int_0^1 \lan \vDelta, \frac{1}{N_1}\bm{\calI}\up{1}(\vTheta^*+t\vDelta)[\vDelta]\ran dt.
}
Then taking $\vDelta=\wh\vDelta_\zeta$ leads to
\eq{
D_{\calL}(\vTheta^*+\wh\vDelta_\zeta,\vTheta^*)=\int_0^1 \lan \wh\vDelta_\zeta, \frac{1}{N_1}\bm{\calI}\up{1}(\vTheta^*+t\wh\vDelta_\zeta)[\wh\vDelta_\zeta]\ran dt. 
}
Since $\wh\vDelta_\zeta\in \calC$ and $\|\wh\vDelta_\zeta\|_F\le \tau'$, we have $\|\wh\vDelta_\zeta\|_*\le 4\sqrt{2r^*}\tau'$. Thus, by Lemma \ref{lm:lm00} (requiring  $4\sqrt{2r^*}\tau'=O(\frac{1}{\sqrt{d_1+d_2}})$, which holds by our assumption that $r^*\lambda\sqrt{d_1+d_2}=O(1)$ and our choice $\tau'$ below), we obtain that, if $n_1\gtrsim (r^*)^2(d_1+d_2+\log n_1)^2$, with probability $1-e^{-C(d_1+d_2+\log n_1)}$,
\eqn{\label{eqn:pr1.02}
D_{\calL}(\vTheta^*+\wh\vDelta_\zeta,\vTheta^*)\ge \kappa_I\|\wh\vDelta_\zeta\|_F^2.
}
where $\kappa_I$ is the constant defined in Lemma \ref{lm:lm00}.

On the other hand, by the convexity of $\calL$ and Lemma F.2 in \cite{fan2018lamm}, we have
\eq{
D_{\calL}(\vTheta^*+\wh\vDelta_\zeta,\vTheta^*) \le \zeta D_{\calL}(\vTheta^*+\wh\vDelta,\vTheta^*).
}
By the KKT condition of \eqref{eqn:pr1.01}, we have $\frac{1}{N_1}\nabla \calL(\wh\vTheta)=-\lambda \vxi$ for $\vxi \in \partial \|\wh\vTheta\|_*$, hence
\aln{\label{eqn:pr1.03}
\zeta D_{\calL}(\vTheta^*+\wh\vDelta,\vTheta^*) &=\frac{1}{N_1}\lan \nabla\calL(\wh\vTheta)-\nabla\calL(\vTheta^*),\wh\vDelta_\zeta \ran = -\lan \lambda\vxi+\frac{1}{N_1}\nabla \calL(\vTheta^*), \wh\vDelta_\zeta \ran \nn \\
& \le \lambda\|\vxi\|_{op}\|\wh\vDelta_\zeta \|_*+\|\frac{1}{N_1}\nabla \calL(\vTheta^*)\|_{op} \|\wh\vDelta_\zeta \|_* \nn \\
&\le \frac{3}{2}\lambda\|\wh\vDelta_\zeta\|_*\le 6\sqrt{2r^*}\lambda\|(\wh\vDelta_\zeta)_{\ol{\calM}}\|_F \le  6\sqrt{2r^*}\lambda\|\wh\vDelta_\zeta\|_F,
}
where the third-to-last inequality holds by the choice of $\lambda \ge 2\|\frac{1}{N_1}\nabla \calL(\vTheta^*)\|_{op}$, and $\|\vxi\|_{op}\le 1$. 
Finally, \eqref{eqn:pr1.02} and \eqref{eqn:pr1.03} combined imply that
\eqn{\label{eqn:pr1.04}
\|\wh\vDelta_\zeta\|_F\le 6\sqrt{2r^*}\frac{\lambda}{\kappa_I}.
}
If $\zeta<1$, then $\|\wh\vDelta_\zeta\|_F=\tau'$ by the definition of $\zeta$, which contradicts \eqref{eqn:pr1.04} if we choose $\tau' > 6\sqrt{2r^*}\frac{\lambda}{\kappa_I}$. Hence $\zeta=1$ and thus $\wh\vDelta=\wh\vDelta_\zeta$. It follows that
\al{
&\|\wh\vDelta\|_F\le 6\sqrt{2r^*}\frac{\lambda}{\kappa_I}, \qquad \text{and}\\
&\|\wh\vDelta\|_*\le \|\wh\vDelta_{\ol{\calM}}\|_*+\|\wh\vDelta_{\ol{\calM}^\perp}\|_*\le 4\|\wh\vDelta_{\ol{\calM}}\|_*\le 4\sqrt{2r^*}\|\wh\vDelta\|_F\le 48\frac{r^*\lambda}{\kappa_I}.
}

\medskip\noindent
\textbf{Step 2 (Consider $b\ge 2$).}
Write 
$\wh\vDelta_j := \vThetaBatch{j} - \vTheta^*  \; \text{for }j=1,\ldots, b,$ and
define
\eq{
\zeta_b:=\min\left\{1,\frac{\tau'}{\|\wh\vDelta_b\|_F}\right\}, \qquad  \wh\vDelta_{\zeta_b}:=\zeta_b \wh\vDelta_b, \qquad \wThetaBatch{b}:= \vTheta^*+ \wh\vDelta_{\zeta_b}.
}
Note that we have $\|\wh\vDelta_{\zeta_b}\|_F\le \tau'$.
Assume that for all $1\le j\le b-1$,
\eq{
\|\wh\vDelta_j \|_*  \le  C  r^*\lambda_j,
\qquad
\|\wh\vDelta_j \|_F  \le  C\sqrt{r^*}\lambda_j.
}
We show that $\wh\vDelta_b$ satisfies a similar bound.

Recall the definition of the convex surrogate function
\eq{
\wt\calL\up{b}(\vTheta):= \calL\up{b}(\vTheta)+\lan \sum_{j=1}^{b-1} \vS\up{j}(\vThetaBatch{j}),\vTheta \ran +\frac{1}{2}\sum_{j=1}^{b-1} \lan \vTheta-\vThetaBatch{j},\bm{\calI}\up{j}[\vTheta-\vThetaBatch{j}] \ran,
}
and the online estimate is
\eqn{\label{eqn:step2obj}
\vThetaBatch{b}=\argmin_{\vTheta\in \mbR^{d_1\times d_2}} \left\{\frac{1}{N_b} \wt\calL\up{b} (\vTheta)+\lambda_b\|\vTheta\|_*\right\}.
}
By the optimality of $\vThetaBatch{b}$ and the convexity of the objective function, $\wThetaBatch{b}$ satisfies 
\eq{
\frac{1}{N_b} \wt\calL\up{b} (\wThetaBatch{b})+\lambda_b\|\wThetaBatch{b}\|_* \le \frac{1}{N_b} \wt\calL\up{b} (\vTheta^*)+\lambda_b\|\vTheta^*\|_*.
}
Rearranging yields
\eq{
\frac{1}{N_b}\left(\wt\calL\up{b}(\vTheta^*+\wh\vDelta_{\zeta_b})-\wt\calL\up{b} (\vTheta^*)\right) \le \lambda_b\left(\|\vTheta^*\|_*-\|\vTheta^*+\wh\vDelta_{\zeta_b}\|_*\right).
}
Choosing $\lambda_b$ such that $\lambda_b\ge 2\|\nabla \wt\calL\up{b} (\vTheta^*)/N_b\|_{op}$ (this will be shown to hold in Step 3 below), from convexity, we have
\al{
\frac{1}{N_b}\left(\wt\calL\up{b}(\vTheta^*+\wh\vDelta_{\zeta_b})-\wt\calL\up{b} (\vTheta^*)\right) &\ge \frac{1}{N_b}\lan \nabla \wt\calL\up{b} (\vTheta^*) , \wh\vDelta_{\zeta_b} \ran \ge -\left\|\frac{1}{N_b}\nabla \wt\calL\up{b} (\vTheta^*)\right\|_{op}  \|\wh\vDelta_{\zeta_b}\|_*\\
&\ge  -\frac{\lambda_b}{2}\|\wh\vDelta_{\zeta_b}\|_*.
}
Therefore,
\eq{
-\frac{\lambda_b}{2}\|\wh\vDelta_{\zeta_b}\|_* \le \lambda_b(\|\vTheta^*\|_*-\|\vTheta^*+\wh\vDelta_{\zeta_b}\|_*).
}
Now using the same arguments as in Step 1, we get
\eq{
\|\calP_{\ol{\calM}^\perp}\wh\vDelta_{\zeta_b}\|_* \le 3\|\calP_{\ol\calM}\wh\vDelta_{\zeta_b}\|_*,
}
that is $\wh\vDelta_{\zeta_b} \in \calC$.

Next, for any $\vDelta\in \mbR^{d_1\times d_2}$, define the symmetric Bregman divergence of $\wt\calL\up{b}$ as
\eq{
D_{\wt\calL\up{b}}(\vTheta^*+\vDelta,\vTheta^*):= \frac{1}{N_b}\lan \nabla \wt\calL\up{b}(\vTheta^*+\vDelta) -\nabla \wt\calL\up{b}(\vTheta^*),\vDelta\ran. 
}
Then taking $\vDelta= \wh\vDelta_{\zeta_b}$, again, by the KKT condition of \eqref{eqn:step2obj}, we have $\frac{1}{N_b}\nabla \wt\calL(\vThetaBatch{b})=-\lambda_b \vxi_b$ for $\vxi_b \in \partial \|\vThetaBatch{b}\|_*$. Then by the convexity of $\wt\calL\up{b}$ and Lemma F.2 in \cite{fan2018lamm}, 
\aln{\label{eqn:breg_upper}
D_{\wt\calL\up{b}}(\vTheta^*+\wh\vDelta_{\zeta_b},\vTheta^*) &\le \zeta_b D_{\wt\calL\up{b}}(\vTheta^*+\wh\vDelta_b,\vTheta^*) \le \frac{1}{N_b}\lan \nabla\wt\calL(\vThetaBatch{b})-\nabla\wt\calL(\vTheta^*),\wh\vDelta_{\zeta_b} \ran \nn \\
&= -\lan \lambda_b\vxi_b+\nabla \wt\calL(\vTheta^*), \wh\vDelta_\zeta \ran \le \lambda_b\|\vxi_b\|_{op}\|\wh\vDelta_{\zeta_b} \|_*+\|\frac{1}{N_b}\nabla \wt\calL(\vTheta^*)\|_{op} \|\wh\vDelta_{\zeta_b} \|_* \nn \\
&\le \frac{3}{2}\lambda_b\|\wh\vDelta_{\zeta_b}\|_* \le 6\sqrt{2r^*}\lambda_b\|\wh\vDelta_{\zeta_b}\|_F,
} 
where the last inequality holds by the choice of $\lambda_b\ge 2\|\nabla \wt\calL\up{b} (\vTheta^*)/N_b\|_{op}$ and $\|\vxi_b\|_{op}\le 1$. 

Next, we derive a lower bound for $D_{\wt\calL\up{b}}(\vTheta^*+\vDelta,\vTheta^*)$. Taking the gradient of $\wt\calL\up{b}(\vTheta)$ with respect to $\vTheta$, we obtain
\eq{
\nabla \wt\calL\up{b}(\vTheta) = \nabla \calL\up{b}(\vTheta) + \sum_{j=1}^{b-1} \vS\up{j}(\vThetaBatch{j})+\sum_{j=1}^{b-1}\bm\calI\up{j}(\vThetaBatch{j})[\vTheta-\vThetaBatch{j}].
}
Plugging in the gradient in the Bregman divergence yields 
\eqn{\label{eqn:db_decomp}
D_{\wt\calL\up{b}}(\vTheta^*+\wh\vDelta_{\zeta_b},\vTheta^*) = \frac{1}{N_b}\lan \nabla \calL\up{b}(\vTheta^*+\wh\vDelta_{\zeta_b})-\nabla \calL\up{b}(\vTheta^*), \wh\vDelta_{\zeta_b}\ran+ \frac{1}{N_b} \sum_{j=1}^{b-1}\lan \wh\vDelta_{\zeta_b}, \bm\calI\up{j}(\vThetaBatch{j})[\wh\vDelta_{\zeta_b}]\ran.
}

For the first term on the RHS of \eqref{eqn:db_decomp}, by the second-order integral representation as in Step 1, 
\eq{
\frac{1}{N_b}\lan \nabla \calL\up{b}(\vTheta^*+\wh\vDelta_{\zeta_b})-\nabla \calL\up{b}(\vTheta^*), \wh\vDelta_{\zeta_b}\ran = \frac{1}{N_b} \int_0^1 \lan \wh\vDelta_{\zeta_b}, \bm{\calI}\up{b}(\vTheta^*+t\wh\vDelta_{\zeta_b})[\wh\vDelta_{\zeta_b}]\ran dt.
}
Since $\wh\vDelta_{\zeta_b} \in \calC$ and by construction $\|\wh\vDelta_{\zeta_b}\|_F\le \tau'$, we have $\|\wh\vDelta_{\zeta_b}\|_*\le 4\sqrt{2r^*}\|\wh\vDelta_{\zeta_b}\|_F=O(\frac{1}{\sqrt{d_1+d_2}})$. Then, by Lemma \ref{lm:lm00}, if $n_b\gtrsim(r^*)^2(d_1+d_2+\log n_b)^2$, with probability $1-e^{-C(d_1+d_2+\log n_b)}$,
\eq{
 \lan \wh\vDelta_{\zeta_b}, \frac{1}{n_b}\bm{\calI}\up{b}(\vTheta^*+t\wh\vDelta_{\zeta_b})[\wh\vDelta_{\zeta_b}]\ran \ge \kappa_I\|\wh\vDelta_{\zeta_b}\|_F^2,
}
and hence,
\eqn{\label{eqn:db_term1}
\frac{1}{N_b}\lan \nabla \calL\up{b}(\vTheta^*+\wh\vDelta_{\zeta_b})-\nabla \calL\up{b}(\vTheta^*), \wh\vDelta_{\zeta_b}\ran \ge \frac{n_b}{N_b}\kappa_I\|\wh\vDelta_{\zeta_b}\|_F^2.
}

On the other hand, by Lemma \ref{lm:lm00} again for each batch $j\le b-1$, we have
 \eq{
 \lan \wh\vDelta_{\zeta_b}, \frac{1}{n_j}\bm\calI\up{j}(\vThetaBatch{j})[\wh\vDelta_{\zeta_b}]\ran \ge \kappa_I\|\wh\vDelta_{\zeta_b}\|_F^2,
 }
 since $\|\wh\vDelta_j\|_* \lesssim r^*\lambda_j\lesssim \frac{1}{\sqrt{d_1+d_2}}$. Thus the second term on the RHS of \eqref{eqn:db_decomp} can be bounded from below by
 \eqn{\label{eqn:db_term2}
 \frac{1}{N_b} \sum_{j=1}^{b-1}\lan \wh\vDelta_{\zeta_b}, \bm\calI\up{j}(\vThetaBatch{j})[\wh\vDelta_{\zeta_b}]\ran  \ge \kappa_I\sum_{j=1}^{b-1}\frac{n_j}{N_b}\|\wh\vDelta_{\zeta_b}\|_F^2 =\frac{N_{b-1}}{N_b}\kappa_I\|\wh\vDelta_{\zeta_b}\|_F^2.
 }
 Combining \eqref{eqn:db_decomp}, \eqref{eqn:db_term1} and \eqref{eqn:db_term2}, we obtain that with probability $1-\sum_{j=1}^b e^{-C(d_1+d_2+\log n_b)}$,
 \eq{
 D_{\wt\calL\up{b}}(\vTheta^*+\wh\vDelta_{\zeta_b},\vTheta^*) \ge \left(\frac{n_b}{N_b}+\frac{N_{b-1}}{N_b}\right)\kappa_I\|\wh\vDelta_{\zeta_b}\|_F^2=\kappa_I\|\wh\vDelta_{\zeta_b}\|_F^2.
 }

Applying the lower bound above, combined with the upper bound in \eqref{eqn:breg_upper} gives
\eq{
 \kappa_I\|\wh\vDelta_{\zeta_b}\|_F^2 \le 6\sqrt{2r^*}\lambda_b\|\wh\vDelta_{\zeta_b}\|_F,
}
which implies
\eq{
\|\wh\vDelta_{\zeta_b}\|_F \le 6\sqrt{2r^*}\frac{\lambda_b}{\kappa_I}.
}
Finally, the same truncation argument as in Step 1 implies $\zeta_b=1$, and therefore,
\eq{
\|\wh\vDelta_b\|_F\le 6\sqrt{2r^*}\frac{\lambda_b}{\kappa_I}, \qquad \|\wh\vDelta_b\|_*\le 48\frac{r^*\lambda_b}{\kappa_I}.
}

\textbf{Step 3 (Choose appropriate values of $\lambda_j$)} We need to choose $\lambda_j$ to guarantee that $\lambda_1 \ge 2\|\frac{1}{N_1}\nabla \calL^{(1)}(\vTheta^*)\|_{op}$ and $\lambda_b\ge 2\|\nabla \wt\calL\up{b} (\vTheta^*)/N_b\|_{op}$ for $b\ge 2$. By Lemma \ref{lm:grad_op1},  with probability $1-e^{-C(d_1+d_2+\log n_1)}-e^{-Cn_1}$,
\eq{
\left\|\frac{1}{n_1}\sum_{i\in D_1}\varepsilon_i\vX_i\right\|_{op} \le C \sqrt{\frac{d_1+d_2+\log n_1}{n_1}},
}
and thus our choice of $\lambda_1=C \sqrt{\frac{d_1+d_2+\log n_1}{n_1}}$ for a sufficiently large constant $C>0$ is appropriate.

By Lemma \ref{lem:grawt}, if $\lambda_j=C \sqrt{\frac{d_1+d_2+\log N_j}{N_j}}$, $j\le b$ satisfy that 
\eqn{\label{eqn:lamreq}
\lambda_b\gg r^*\sqrt{d_1+d_2+\log N_b}\sum_{j=1}^{b-1}\frac{n_j}{N_b}\lambda_j^2
}
(and similar requirement for all $\lambda_{b'}$ with $2\le b'<b$), $\lambda_b\ge 2\|\nabla \wt\calL\up{b} (\vTheta^*)/N_b\|_{op}$ holds (and also for all previous batches $b'\le b$) with probability $1-e^{-C(d_1+d_2+\log N_b)}-\sum_{j=1}^b e^{-CN_j}-\sum_{j=1}^{b-1} e^{-C(d_1+d_2+\log n_j)}$ . Note that \eqref{eqn:lamreq} indeed holds by our assumption that $\frac{r^*(d_1+d_2+\log N_b)(1+\log(N_b/N_1))}{\sqrt{N_b}}=o(1)$, and the bound $\sum_{j=1}^b\frac{n_j}{N_b}\le 1+\log(N_b/N_1)$ (see Lemma 3 of \cite{han2021online}).
\end{proof}

\begin{proof}[\textbf{Proof of Theorem \ref{th:th02}}]
To ease notation, define the aggregated information operator
\eq{
\wh{\bm \calI}_b[\vH]:=\frac{1}{N_b}\sum_{j=1}^b {\bm{\calI}}\up{j}(\vThetaBatch{j})[\vH] = \frac{1}{N_b}\sum_{j=1}^b\sum_{i\in D_j}\phi''\left(\lan \vThetaBatch{j},\vX_i\ran\right)\lan \vX_i,\vH\ran  \vX_i,
}
and denote the population (expected) information operator at $\vTheta^*$ as $\bm\calI$. 

Let $\vDelta:=\wh{\vH}\up{b}-\vH^*$. By the optimality of $\wh\vH\up{b}$, we obtain the basic inequality
\eq{
\frac{1}{2}\lan \wh\vH\up{b}, \wh{\bm \calI}_b[\wh\vH\up{b}]\ran-\lan \vA,\wh\vH\up{b}\ran+\gamma_b\|\wh\vH\up{b}\|_* \le \frac{1}{2}\lan \vH^*, \wh{\bm \calI}_b[\vH^*]\ran-\lan \vA,\vH^*\ran+\gamma_b\|\vH^*\|_*.
}
Now write $\wh \vH\up{b}= \vH^*+\vDelta$ and rearrange to get
\eq{
\frac{1}{2}\Big(
\lan \vH^*+\vDelta,\wh{\bm{\calI}}_b[\vH^*+\vDelta]\ran
-\lan \vH^*,\wh{\bm{\calI}}_b[\vH^*]\ran
\Big)
\le \lan \vA,\vDelta\ran
+\gamma_b\big(\|\vH^*\|_*-\|\vH^*+\vDelta\|_*\big).
}
Noting that
\eq{
\lan \vH^*+\vDelta,\wh{\bm{\calI}}_b[\vH^*+\vDelta]\ran
-\lan \vH^*,\wh{\bm{\calI}}_b[\vH^*]\ran
=
2\lan \vDelta,\wh{\bm{\calI}}_b[\vH^*]\ran
+\lan \vDelta,\wh{\bm{\calI}}_b[\vDelta]\ran,
}
we have
\eqn{\label{eqn:basic-ineq-H}
\frac{1}{2}\lan \vDelta,\wh{\bm{\calI}}_b[\vDelta]\ran
 \le 
\lan \vA-\wh{\bm{\calI}}_b[\vH^*],\vDelta\ran
+\gamma_b\big(\|\vH^*\|_*-\|\vH^*+\vDelta\|_*\big).
}
We note that, due to $\vA=\bm\calI[\vH^*]$, 
\eq{
\lan \vA-\wh{\bm{\calI}}_b[\vH^*],\vDelta\ran
=
\lan (\bm\calI-\wh{\bm{\calI}}_b)[\vH^*],\vDelta\ran.
}
Also,
by decomposability of the nuclear norm similar to the proof of Theorem \ref{th:th01}, we have
\eqn{\label{eqn:decomp-H}
\|\vH^*\|_*-\|\vH^*+\vDelta\|_*
\le
\|\calP_{\ol{\calM}_H}\vDelta\|_*-\|\calP_{\ol{\calM}_H^\perp}\vDelta\|_*.
}

Define the event
\eqn{\label{eqn:event-dev1}
\calE_{b}:=\left\{\big\|(\wh{\bm{\calI}}_b-\bm\calI)[\vH^*]\big\|_{op}\le \frac{\gamma_b}{2}\right\}.
}
Conditional on $\calE_{b}$, we have
\eq{
\lan (\bm\calI-\wh{\bm{\calI}}_b)[\vH^*],\vDelta\ran
\le
\big\|(\wh{\bm{\calI}}_b-\bm\calI)[\vH^*]\big\|_{op} \|\vDelta\|_*
\le
\frac{\gamma_b}{2}\|\vDelta\|_*.
}
Plugging this and \eqref{eqn:decomp-H} into \eqref{eqn:basic-ineq-H}, we get 
\al{
\frac{1}{2}\lan \vDelta,\wh{\bm{\calI}}_b[\vDelta]\ran
&\le
\frac{\gamma_b}{2}\|\vDelta\|_*+\gamma_b\Big(\|\calP_{\ol{\calM}_H}\vDelta\|_*-\|\calP_{\ol{\calM}_H^\perp}\vDelta\|_*\Big)\\
&\le
\frac{\gamma_b}{2}\Big(\|\calP_{\ol{\calM}_H}\vDelta\|_*+\|\calP_{\ol{\calM}_H^\perp}\vDelta\|_*\Big)
+\gamma_b\Big(\|\calP_{\ol{\calM}_H}\vDelta\|_*-\|\calP_{\ol{\calM}_H^\perp}\vDelta\|_*\Big).
}
As in the proof of Theorem \ref{th:th01}, this will lead to 
\eq{
\|\calP_{\ol{\calM}_H^\perp}\vDelta\|_*\le 3\|\calP_{\ol{\calM}_H}\vDelta\|_*.
}
Hence $\vDelta\in\calC_H$ on the event $\calE_{b}$.

To obtain a high-probability bound for the event $\calE_{b}$,  it suffices to control $\|(\wh{\bm{\calI}}_b-\bm\calI)[\vH^*]\|_{op}$ by decomposing the deviation term as
\eq{
(\wh{\bm{\calI}}_b-\bm\calI)[\vH^*]
=
(\wh{\bm\calI}_b-\wh{\bm\calI}_b^*)[\vH^*]
+
(\wh{\bm\calI}_b^*-\bm\calI)[\vH^*],
}
where we define
\eq{
\wh{\bm\calI}_b^*
:=\frac{1}{N_b}\sum_{j=1}^b\sum_{i\in D_j}
\phi''\left(\lan \vTheta^*,\vX_{i}\ran\right)( \vX_{i}\otimes \vX_{i}).
}

Since 
$\|\vThetaBatch{j}-\vTheta^*\|_F\le C\sqrt{r^*}\lambda_j$ for $j\le b$,
Lemma \ref{lem:deviation} implies that with probability $1-be^{-C\log N_b}-\sum_{j=1}^be^{-C(d_1+d_2+\log n_j)}$,
\al{
\big\|(\wh{\bm\calI}_b-\wh{\bm\calI}_b^*)[\vH^*]\big\|_{op}
&\le
C L_\phi\sigma_X^2\|\vH^*\|_F 
\sqrt{\log N_b}\sqrt{d_1+d_2+\log N_b}
\sqrt{r^*}\Big(\sum_{j=1}^b\frac{n_j}{N_b}\lambda_j\Big)\\
&\le
C L_\phi\sigma_X^2\|\vH^*\|_F 
\sqrt{\log N_b}\sqrt{d_1+d_2+\log N_b}
\sqrt{r^*}\Big(\sum_{j=1}^b\frac{n_j}{N_b}\sqrt{\frac{d_1+d_2+\log N_b}{N_j}}\Big)\\
&\le
C L_\phi\sigma_X^2\|\vH^*\|_F \sqrt{\frac{r^*\log N_b}{N_b}}(d_1+d_2+\log N_b),
}
where the last bound used that $\sum_{j=1}^b\frac{n_j}{\sqrt{N_j}}\le 2\sqrt{N_b}$ (Lemma 3 of \cite{han2021online}).

Moreover, Lemma \ref{lem:oracle} yields that with probability $1-e^{-C\log N_b}$,
\eq{
\big\|(\wh{\bm\calI}_b^*-\bm\calI)[\vH^*]\big\|_{op}
\le
C L_\phi\sigma_X^2\|\vH^*\|_F
\left(
\sqrt{\frac{d_1+d_2+\log N_b}{N_b}}
+\frac{d_1+d_2+\log N_b}{N_b}
\right).
}
Therefore, choosing
\al{\label{eqn:gamma-b-choice}
\gamma_b=C \|\vH^*\|_F \sqrt{\frac{r^*\log N_b}{N_b}}(d_1+d_2+\log N_b),
}
for a sufficiently large $C$
ensures that with probability $1-be^{-C\log N_b}-\sum_{j=1}^be^{-C(d_1+d_2+\log n_j)}$,
\eq{
\big\|(\wh{\bm{\calI}}_b-\bm\calI)[\vH^*]\big\|_{op}\le \frac{\gamma_b}{2}.
}
We now need a lower bound for 
\eq{
\inf_{\vDelta\in\calC_H\setminus\{\bm0\}}
\frac{\lan \vDelta,\wh{\bm{\calI}}_b[\vDelta]\ran}{\|\vDelta\|_F^2}.
}
By Lemma~\ref{lm:lm00}, with the only difference being that the cone is $\calC_H$ instead of $\calC$ and the rank is $r_H$ instead of $r^*$, provided $n_j\gtrsim r_H^2(d_1+d_2+\log n_j)^2$, with probability $1-\sum_{j=1}^b e^{-C(d_1+d_2+\log n_j)}$,
\eq{
\lan \vDelta,\wh{\bm{\calI}}_b[\vDelta]\ran\ge \kappa_I\|\vDelta\|_F^2,   \forall \vDelta\in\calC_H,
}
for some constant $\kappa_I$.
Using the above derived bounds in \eqref{eqn:basic-ineq-H} leads to that
\al{
\frac{1}{2}\kappa_I\|\vDelta\|_F^2
\le
\frac{1}{2}\lan \vDelta,\wh{\bm{\calI}}_b[\vDelta]\ran
&\le
\frac{\gamma_b}{2}\|\vDelta\|_*
+\gamma_b\Big(\|\calP_{\ol{\calM}_H}\vDelta\|_*-\|\calP_{\ol{\calM}_H^\perp}\vDelta\|_*\Big).
}
Using the same arguments as in Step 1 in the proof of Theorem \ref{th:th01}, we can get 
\eqn{\label{eqn:FH-final}
\|\vDelta\|_F
\lesssim 
\sqrt{r_H}\gamma_b,\qquad \|\vDelta\|_*
\lesssim r_H \gamma_b.
}
 
\end{proof}

\begin{proof}[\textbf{Proof of Theorem~\ref{th:th03}}]
Let $\wh\vDelta_j:=\vThetaBatch{j}-\vTheta^*$ for $j=1,\ldots,b$ and note that 
    \al{
    &\frac{1}{N_b}\sum_{j=1}^b
   \lan \wh\vH\up{b}, 
      \vS\up{j}(\vThetaBatch{j})\ran \\
=&\frac{1}{N_b}\sum_{j=1}^b 
\lan \wh\vH\up{b}, \vS\up{j}(\vTheta^*)+\sum_{i\in D_j}\big(\phi'(\lan \vThetaBatch{j},\vX_i\ran)-\phi'(\lan \vTheta^*,\vX_i\ran)\big)\vX_i\ran\\
=&\frac{1}{N_b}\sum_{j=1}^b 
\lan \wh\vH\up{b}, \vS\up{j}(\vTheta^*)+\sum_{i\in D_j}\phi''\left(\varrho_i\up{j}\right)\lan \wh\vDelta_j,\vX_i\ran \vX_i\ran,
}
where $\varrho_i\up{j}$ lies between $\lan \vTheta^*,\vX_i\ran$ and $\lan \vThetaBatch{j},\vX_i\ran$. 

Recall that $\bm \calI\up{j}\left(\vThetaBatch{j}\right)=\sum_{i\in D_j}
  \phi''\left(\lan \vThetaBatch{j},\vX_i\ran\right) \vX_i\otimes \vX_i$, it follows that
\al{
    &\frac{1}{N_b}\sum_{j=1}^b
   \lan \wh\vH\up{b}, 
      \vS\up{j}(\vThetaBatch{j})\ran \\
=&\frac{1}{N_b}\sum_{j=1}^b 
\lan \wh\vH\up{b}, \vS\up{j}(\vTheta^*)+\bm{\calI}\up{j}\big(\vThetaBatch{j}\big)\big[\wh\vDelta_j\big] \ran\\
&+\underbrace{ \frac{1}{N_b}\sum_{j=1}^b \lan \wh\vH\up{b}, \sum_{i\in D_j}\left(\phi''\left(\varrho_i\up{j}\right)-\phi''\left(\lan \vThetaBatch{j},\vX_i\ran\right)\right)\lan \wh\vDelta_j,\vX_i\ran \vX_i\ran}_{\Pi_1}.
}

By the definition of $\wh\theta\up{b}_{\mathrm{on}}$ in \eqref{eqn:debias-est},
\al{
\wh\theta\up{b}_{\mathrm{on}} - \theta^*
&=
\lan \vA, \wh\vDelta_b\ran
 - \frac{1}{N_b}\sum_{j=1}^b
   \lan \wh\vH\up{b}, 
      \vS\up{j}(\vThetaBatch{j}) 
      + \bm{\calI}\up{j}\big(\vThetaBatch{j}\big)\big[\vThetaBatch{b}-\vThetaBatch{j}\big]
   \ran\\
   &=\lan \vA, \wh\vDelta_b\ran -\frac{1}{N_b}\sum_{j=1}^b 
\lan \wh\vH\up{b}, \vS\up{j}(\vTheta^*)\ran\\
& \qquad -\frac{1}{N_b}\sum_{j=1}^b
   \lan \wh\vH\up{b}, \bm{\calI}\up{j}\big(\vThetaBatch{j}\big)\big[\wh\vDelta_b\big]
   \ran - \Pi_1\\
&=-\frac{1}{N_b}\sum_{j=1}^b 
\lan \vH^*, \vS\up{j}(\vTheta^*)\ran - \underbrace{\frac{1}{N_b}\sum_{j=1}^b 
\lan \wh\vH\up{b}-\vH^*, \vS\up{j}(\vTheta^*)\ran}_{\Pi_3}\\
&\qquad+ \underbrace{\lan \vA-\frac{1}{N_b}\sum_{j=1}^b\bm{\calI}\up{j}\big(\vThetaBatch{j}\big)\left[\wh\vH\up{b}\right],\wh\vDelta_b\ran}_{\Pi_2}-\Pi_1.
}
According to the above result, we only need to show that $|\Pi_i|=o_p(1/\sqrt{N_b})$ for $i=1,2,3$.

For $\Pi_2$, since \eqref{eqn:calibration} is a convex optimization problem, its KKT conditions yield
\eq{
\wh{\bm{\calI}}_b[\wh\vH\up{b}]-\vA+\gamma_b \vG_b=\bm 0,
\qquad \vG_b\in \partial \|\wh\vH\up{b}\|_* .
}
It is well-known that for any $\vG\in\partial\|\wh\vH\up{b}\|_*$ we have
$\|\vG\|_{op}\le 1$. Hence
\eq{
\big\|\wh{\bm{\calI}}_b[\wh\vH\up{b}]-\vA\big\|_{op}
=\gamma_b\|\vG_b\|_{op}\le \gamma_b.
}
Combining the above inequality with the bound derived in Theorem \ref{th:th01}, we have
\al{
\Pi_2&=\lan \vA-\frac{1}{N_b}\sum_{j=1}^b\bm{\calI}\up{j}\big(\vThetaBatch{j}\big)\left[\wh\vH\up{b}\right],\wh\vDelta_b\ran\\
&\le \left\|\vA-\frac{1}{N_b}\sum_{j=1}^b\bm{\calI}\up{j}\big(\vThetaBatch{j}\big)\left[\wh\vH\up{b}\right]\right\|_{op}\cdot\|\wh\vDelta_b\|_*\\
&\le \gamma_b \cdot Cr^* \lambda_b=C r^* \gamma_b\lambda_b
}
By the condition $
\sqrt{N_b} r^* \gamma_b\lambda_b  \to 0$, we have $|\Pi_2|=o_p(1/\sqrt{N_b})$.

For $\Pi_3$, we have 
\eq{
|\Pi_3|\le \| \wh\vH\up{b}-\vH^*\|_*\cdot \left\|\frac{1}{N_b}\sum_{j=1}^b \vS\up{j}(\vTheta^*)\right\|_{op}.
}
By Lemma \ref{lm:grad_op1}, we have that with high probability $1-e^{-CN_b}-e^{-C(d_1+d_2+\log N_b)}$,
\eq{
\left\|\frac{1}{N_b}\sum_{j=1}^b \vS\up{j}(\vTheta^*)\right\|_{op} \lesssim \lambda_b.
}
By Theorem \ref{th:th02}, $ \| \wh\vH\up{b}-\vH^*\|_* \lesssim r_H\gamma_b$. Hence, by the condition $\sqrt{N_b}r_H\gamma_b\lambda_b\to 0$, we have $|\Pi_3|=o_p(1/\sqrt{N_b})$.

For $\Pi_1$, by the boundedness of $\phi'''$, 
\eq{
\big|\phi''(\varrho_i\up{j}) - \phi''(\lan\vThetaBatch{j},\vX_i\ran)\big|
 \le L_\phi \big|\lan\wh\vDelta_j,\vX_i\ran\big|.
}
Then
\al{
|\Pi_1|
&\le \frac{1}{N_b}\sum_{j=1}^b \sum_{i\in D_j}
\Big|\lan \wh\vH\up{b}, \big(\phi''(\varrho_i\up{j})-\phi''\big(\lan \vThetaBatch{j},\vX_i\ran\big)\big)
  \lan \wh\vDelta_j,\vX_i\ran  \vX_i \ran\Big|\\
  &\le \frac{L_\phi}{N_b}\sum_{j=1}^b \sum_{i\in D_j}|\lan \wh\vH\up{b},\vX_i\ran| \cdot \big|\lan \wh\vDelta_j,\vX_i\ran\big|^2\\
  &\le \frac{L_\phi}{N_b}\sum_{j=1}^b \sum_{i\in D_j}|\lan \vH^*,\vX_i\ran| \cdot \big|\lan \wh\vDelta_j,\vX_i\ran\big|^2\\
  &\qquad+\frac{L_\phi}{N_b}\sum_{j=1}^b \sum_{i\in D_j}|\lan \wh\vH\up{b}-\vH^*,\vX_i\ran| \cdot \big|\lan \wh\vDelta_j,\vX_i\ran\big|^2.
}
Define the events
\al{
&\calE_H:=\left\{\max_{1\le i\le N_b} |\lan \vH^*,\vX_i\ran|\le C\sigma_X\|\vH^*\|_F\sqrt{\log N_b} \right\},\\
&\calE_X:=\left\{\max_{1\le i\le N_b} \|\vX_i\|_{op}\le C\sigma_X\sqrt{d_1+d_2+\log N_b}\right\}.
}
Under Assumption \ref{ass:design-noise}, we have
\eq{
P(\calE_H\cap \calE_X) \ge 1-e^{-C\log N_b}-e^{-C(d_1+d_2+\log N_b)}.
}
On $\calE_H\cap \calE_X$,
\eq{
|\Pi_{1}|\le C\frac{L_\phi}{N_b}\left(\|\vH^*\|_F\sqrt{\log N_b}+r_H\gamma_b\sqrt{d_1+d_2+\log N_b}\right)\sum_{j=1}^b\sum_{i\in D_j}\lan \wh\vDelta_j,\vX_i\ran^2.
}
Besides, by Lemma \ref{lem:square}, with probability at least $1-\sum_{j=1}^be^{-C(d_1+d_2+\log n_j)}$,
\eqn{\label{eqn:quad-unif}
\sum_{j=1}^b\sum_{i\in D_j}\lan \wh\vDelta_j,\vX_i\ran^2
\le C\sum_{j=1}^bn_j\|\wh\vDelta_j\|_F^2.
}
Hence,
\al{
|\Pi_{1}|&\le C\frac{L_\phi}{N_b}\left(\|\vH^*\|_F\sqrt{\log N_b}+r_H\gamma_b\sqrt{d_1+d_2+\log N_b}\right)\sum_{j=1}^bn_j\|\wh\vDelta_j\|_F^2\\
&\le C\frac{L_\phi}{N_b}\left(\|\vH^*\|_F\sqrt{\log N_b}+r_H\gamma_b\sqrt{d_1+d_2+\log N_b}\right)(d_1+d_2+\log N_b)r^*\sum_{j=1}^b\frac{n_j}{N_j}\\
&\le CL_\phi\left(\|\vH^*\|_F\sqrt{\log N_b}+r_H\gamma_b\sqrt{d_1+d_2+\log N_b}\right)(d_1+d_2+\log N_b)r^*\frac{1+\log (N_b/N_1)}{N_b},
}
where the last step used $\sum_{j=1}^b\frac{n_j}{N_j}\le 1+\log (N_b/N_1)$ (Lemma 3 in \cite{han2021online}).
Thus $|\Pi_1|=o_p(\frac{1}{\sqrt{N_b}})$ provided
\eq{
\left(\|\vH^*\|_F\sqrt{\log N_b}+r_H\gamma_b\sqrt{d_1+d_2+\log N_b}\right)(d_1+d_2+\log N_b)r^*\frac{1+\log (N_b/N_1)}{\sqrt{N_b}}=o(1).
}

Since we have shown that $|\Pi_i|=o_p(1/\sqrt{N_b})$ for $i=1,2,3$, we have the asymptotic linear representation 
\eq{
\sqrt{N_b}(\wh\theta\up{b}_{\mathrm{on}} - \theta^*)=-\frac{1}{\sqrt{N_b}}\sum_{j=1}^b 
\lan \vH^*, \vS\up{j}(\vTheta^*)\ran+o_p(1).
}
Next, note that 
\eq{
\sum_{j=1}^b 
\lan \vH^*, \vS\up{j}(\vTheta^*)\ran = \sum_{i=1}^{N_b}\big(\phi'(\lan \vTheta^*,\vX_i\ran)-Y_i\big)\lan \vH^*,\vX_i\ran =\sum_{i=1}^{N_b}\varepsilon_i \lan \vH^*,\vX_i\ran,
}
where $\varepsilon_i:=\phi'(\lan \vTheta^*,\vX_i\ran)-Y_i$ satisfies $\mbE[\varepsilon_i|\vX_i]=0$ and $\mbE[\varepsilon_i^2|\vX_i]=\phi''(\lan \vTheta^*,\vX_i\ran)$, hence
\eq{
\Var(\varepsilon\lan \vH^*,\vX\ran)=\mbE[\phi''(\lan \vTheta^*,\vX\ran)\lan \vH^*,\vX\ran^2]=:\nu^*
}
Therefore, by the Lindeberg-Feller central limit theorem,
\eq{
\frac{1}{\sqrt{N_b\nu^*}}\sum_{i=1}^{N_b}\varepsilon_i \lan \vH^*,\vX_i\ran \stackrel{d}{\Rightarrow} \calN(0,1),
}
which immediately implies
\eq{
\sqrt{\frac{N_b}{\nu^*}}(\wh\theta\up{b}_{\mathrm{on}} - \theta^*) \stackrel{d}{\Rightarrow} \calN(0,1).
}

Next, recall that
\eq{
\nu^*
:=\mbE \left[\phi'' \big(\lan \vTheta^*,\vX\ran\big)\lan \vH^*,\vX\ran^2\right] = \lan \vH^*,\vA\ran.
}
Then
\al{
|\wh\nu_b-\nu^*|&=\left|\lan \wh\vH\up{b}, \wh{\bm{\calI}}_b[\wh\vH\up{b}]\ran -\lan \vH^*,\vA\ran \right| \le \left|\lan \wh\vH\up{b}, \wh{\bm{\calI}}_b[\wh\vH\up{b}]-\vA\ran \right|+\left|\lan \wh\vH\up{b}-\vH^*,\vA\ran \right|\\
&\lesssim \left(\|\vH^*\|_*+\|\wh\vH\up{b}-\vH^*\|_*\right)\gamma_b+\|\wh\vH\up{b}-\vH^*\|_F\|\vA\|_F=o_p(1),
}
where in the 3rd step we used that $\|\wh{\bm{\calI}}_b[\wh\vH\up{b}]-\vA\|_{op}\lesssim \gamma_b$ as shown in the proof above.
This completes the proof.
\end{proof}

\section{Lemmas}\label{app:lemma}
\begin{lemma}\label{lem:Xop}
    Let $\vX\in \mbR^{d_1\times d_2}$ and ${\rm vec}(\vX)$ is sub-Gaussian with parameter $\sigma_X$. Let $\{\vX_i\}_{i=1}^n$ be i.i.d. copies of $\vX$. Then there exists a positive constant $C$ (can be chosen to be sufficiently large) such that
    \eq{
    P\left(\max_{1\le i\le n}\|\vX_i\|_{op}\ge C\sigma_X\left(\sqrt{d_1+d_2+\log n+t}\right)\right)\le 2e^{-C(d_1+d_2+\log n+t)},\;\forall t>0.
    }
\end{lemma}
\begin{proof}
Let $\calN^{d_1}$ and $\calN^{d_2}$ be the $\frac{1}{4}$-covering of unit ball $\calS^{d_1-1}$ and $\calS^{d_2-1}$, respectively. Note that for any $\vu\in\calS^{d_1-1}, \vv\in\calS^{d_2-1}$, we can find $\wt\vu\in \calN^{d_1}$ and $\wt\vv\in \calN^{d_2}$ such that
\al{
\vu\trans \vX_i\vv&= (\vu-\wt\vu)\trans \vX_i\vv+\wt\vu\trans \vX_i(\vv-\wt\vv)+\wt\vu\trans\vX_i\wt\vv\\
&\le \frac{1}{4}\|\vX_i\|_{op}+\frac{1}{4}\|\vX_i\|_{op}+\wt\vu\trans\vX_i\wt\vv.
}
Take the supremum over $\vu\in \calS^{d_1-1}$ and $\vv\in \calS^{d_2-1}$, we have
\eq{
\|\vX_i\|_{op}\le\frac{1}{2}\|\vX_i\|_{op}+\max_{\wt\vu\in \calN^{d_1},\wt\vv\in \calN^{d_2}}\wt\vu\trans\vX_i\wt\vv,
}
which implies 
\eq{
\|\vX_i\|_{op}\le 2\max_{\wt\vu\in \calN^{d_1}, \wt\vv\in \calN^{d_2}}|\wt\vu\trans\vX_i\wt\vv|. 
}
For unit vectors $\wt\vu\in \calS^{d_1-1}$ and $\wt\vv\in \calS^{d_2-1}$, $\wt\vu\trans\vX_i\wt\vv=\lan \vecop(\vX_i),\wt\vv\otimes \wt\vu\ran$ is sub-Gaussian with parameter $\sigma_X$. Therefore, for all $x\ge 0$,
\eq{
P\left(|\wt\vu\trans\vX_i\wt\vv| \ge x\right)\le 2\exp\left\{-C\frac{x^2}{\sigma_X^2}\right\}.
}
Hence, applying a union bound over $\calN^{d_1}\times \calN^{d_2}$, for any $x\ge 0$,
\eqn{\label{eqn:xopnorm}
P\left(\|\vX_i\|_{op}\ge 2x\right) \le P\left(\max_{\wt\vu\in \calN^{d_1}, \wt\vv\in \calN^{d_2}}|\wt\vu\trans\vX_i\wt\vv|\ge x\right)\le 2\cdot 9^{d_1+d_2}\exp\{-Cx^2/\sigma_X^2\},
} 
since $|\calN^{d_1}|\le 9^{d_1}$ and $|\calN^{d_2}|\le 9^{d_2}$. By another union bound over $i=1,\ldots,n$,
\eq{
P\left(\max_{1\le i\le n}\|\vX_i\|_{op}\ge x\right)\le 2\exp\left\{\log n +(d_1+d_2)\log 9 - C\frac{x^2}{4\sigma_X^2}\right\}.
}
Choosing $x= C\sigma_X\sqrt{d_1+d_2+\log n+t}$ with $C>0$ large enough, we have
\eq{
P\left(\max_{1\le i\le n}\|\vX_i\|_{op}\ge C\sigma_X\sqrt{d_1+d_2+\log n+t}\right)\le 2e^{-C(d_1+d_2+\log n+t)}.
}
\end{proof}

\begin{lemma}\label{lm:lm00}
Let $\{\vX_i\}_{i=1}^n$ be i.i.d. random matrices in $\mbR^{d_1\times d_2}$ with ${\rm vec}(\vX_i)$ being sub-Gaussian with parameter $\sigma_X$. Let $\calC$ be the cone defined in \eqref{eqn:cone} and let $\tau=O(\frac{1}{\sqrt{d_1+d_2}})$. Let $\vSigma:=\mbE[\vecop(\vX)\vecop(\vX)\trans ]$ and assume $\vSigma \succeq k_1 I_{d_1d_2}$ for some $k_1>0$. For a sufficiently large constant $C_0>0$, define 
    \eqn{\label{eqn:as01}
    m_0 := \inf_{|u|\le C_0\|\vTheta^*\|_F+C_0\tau\sqrt{d_1+d_2}} \phi''(u)>0.
    }
Then for $n$ satisfying that
\eq{
n \gtrsim (r^*)^2(d_1+d_2+t)^2, 
}
with probability at least $1-e^{-C(d_1+d_2+t)}$,
\eq{
\inf_{\|\vDelta'\|_*\le \tau,\vDelta\in\calC\setminus\{\bm0\}} \frac{\lan \vDelta, \wh{\bm{\calI}}(\vTheta^*+\vDelta')[\vDelta] \ran}{\|\vDelta\|_F^2} \ge \frac{m_0k_1}{4}:=\kappa_I,
}
where $\wh{\bm{\calI}}(\vTheta)=\frac{1}{n}\sum_{i=1}^n\phi''(\lan\vTheta,\vX_i\ran)\vX_i\otimes\vX_i$.

\end{lemma}

\begin{proof}
     Define the truncated sets
   \al{
    &\calA:=\left\{|\lan \vX, \vTheta^*\ran|\le C_0\|\vTheta^*\|_F, \|\vX\|_{op}\le C_0\sqrt{d_1+d_2}\right\},\\
    &\calA_i:=\left\{|\lan \vX_i, \vTheta^*\ran|\le C_0\|\vTheta^*\|_F, \|\vX_i\|_{op}\le C_0\sqrt{d_1+d_2}\right\},\qquad  i=1,\ldots,n.
    }
    
    For any $\vDelta'$ with $\|\vDelta'\|_*\le \tau$, on the event $\calA_i$,
    \eq{
    |\lan \vX_i,\vDelta'\ran|\le \|\vX_i\|_{op} \|\vDelta'\|_*\le C_0\sqrt{d_1+d_2}\tau,
    }
    and
    \eq{
    |\lan \vX_i,\vTheta^*+\vDelta'\ran| \le |\lan \vX_i,\vTheta^*\ran| +|\lan \vX_i,\vDelta'\ran|\le C_0\|\vTheta^*\|_F+C_0\sqrt{d_1+d_2}\tau.
    }
    Therefore, by the definition of $m_0$ in \eqref{eqn:as01},
    \al{
    \lan \vDelta, \wh{\bm{\calI}}(\vTheta^*+\vDelta')[\vDelta]\ran &= \frac{1}{n}\sum_{i=1}^n\phi''(\lan \vX_i,\vTheta^*+\vDelta'\ran)\lan \vX_i,\vDelta\ran^2 \\
    &\ge \frac{1}{n}\sum_{i=1}^n m_0 \mathbf 1_{\calA_i}\lan \vX_i,\vDelta\ran^2.
    }
It follows that 
\eq{
\lan \vDelta, \wh{\bm{\calI}}(\vTheta^*+\vDelta')[\vDelta] \ran\ge m_0\cdot\frac{1}{n}\sum_{i=1}^n\mathbf 1_{\calA_i}\lan \vX_i,\vDelta\ran^2.\label{eqn:lowerA}
}
So it suffices to show a uniform lower bound $\frac{1}{n}\sum_{i=1}^n\mathbf 1_{\calA_i}\lan \vX_i,\vDelta\ran^2 \gtrsim \|\vDelta\|_F^2$ over $\vDelta\in \calC$ with high probability.

Let $Z:=\lan \vX,\vDelta \ran$. Since $\vSigma \succeq k_1 I_{d_1d_2}$, we have 
\al{
\mbE[Z^2\mathbf{1}_{\calA}] = \mbE[Z^2]-\mbE[Z^2 \mathbf{1}_{\calA^c}] &\ge \mbE[Z^2]-\left(\mbE[Z^4]^{1/2}P(\calA^c)^{1/2}\right)\\
&\ge k_1\|\vDelta\|_F^2-\left(\mbE[Z^4]^{1/2}P(\calA^c)^{1/2}\right).
}
Since $Z = \lan \vX,\vDelta\ran$ is sub-Gaussian with $\|Z\|_{\psi_2}\le C\sigma_X\|\vDelta\|_F$, its fourth moment satisfies (see, e.g., (2.15) in \cite{vershynin2018high}) 
\eq{
\mbE[Z^4]\le C \sigma_X^4\|\vDelta\|_F^4.
}
Also, $\lan \vX, \vTheta^*\ran$ is sub-Gaussian with $\|\lan \vX, \vTheta^*\ran\|_{\psi_2} \le C\sigma_X\|\vTheta^*\|_F$, hence for some constants $C_1,C_2$, 
 \al{
P(\calA^c)&\le P\left(\left|\lan \vX, \vTheta^*\ran\right|\ge C_0\|\vTheta^*\|_F\right) + P(\|\vX\|_{op} \ge C_0\sqrt{d_1+d_2})\\
&\le 2\exp\left(-C_1\frac{C_0^2}{\sigma^2_X}\right)+2\exp\left((d_1+d_2)\log9-C_2\frac{C_0^2(d_1+d_2)}{\sigma_X^2}\right),
}
 where the second term follows from \eqref{eqn:xopnorm} in the proof of Lemma \ref{lem:Xop} by taking $x\asymp C_0\sqrt{d_1+d_2}$.
Choosing $C_0$ to be a sufficiently large constant, we then have $P(\calA^c)$ being a sufficiently small constant. 
Therefore, if $C_0$ is chosen to be large enough,
\eq{
\mbE[Z^4]^{1/2}P(\calA^c)^{1/2}\le \frac{k_1}{2}\|\vDelta\|_F^2.
}
Then for all $\vDelta \in \calC$,
\eqn{\label{eqn:as04}
\mbE[\mathbf{1}_{\calA}\lan \vX,\vDelta \ran^2]=\mbE[Z^2\mathbf{1}_{\calA}] \ge k_1\|\vDelta\|_F^2-\frac{k_1}{2}\|\vDelta\|_F^2=\frac{k_1}{2}\|\vDelta\|_F^2.
}

Define the function class
\eq{
\calF:=\{f_{\vDelta}(\vX):=\mathbf{1}_{\calA} \lan \vX,\vDelta \ran^2:\vDelta \in \calT_1\},
}
where
\eq{
\calT_1=\{\vDelta\in\calC: \|\vDelta\|_F\le 1\}.
}
Then
\eqn{\label{eqn:as05}
\inf_{\vDelta \in \calT_1} \mbP_n f_{\vDelta} \ge \inf_{\vDelta \in \calT_1} \mbP f_{\vDelta} - \sup_{\vDelta \in \calT_1}\left|\left(\mbP_n-\mbP\right)f_{\vDelta}\right|.
}
So it suffices to upper bound $\sup_{\vDelta \in \calT_1}\left|\left(\mbP_n-\mbP\right)f_{\vDelta}\right|$.

Let $\sigma_1,\ldots, \sigma_n$ be i.i.d. Rademacher random variables independent of $\{\vX_i\}$. By symmetrization,
\eq{
\mbE\left[\sup_{\vDelta\in \calT_1} |(\mbP_n -\mbP)f_{\vDelta}|\right] \le 2 \mbE\left[\sup_{\vDelta\in \calT_1}\left|\frac{1}{n}\sum_{i=1}^n\sigma_if_{\vDelta}(\vX_i)\right|\right].
}
On $\calA_i$, we have $\|\vX_i\|_{op}\le C_0\sqrt{d_1+d_2}$, so for $\vDelta\in \calT_1$ , 
\eq{
|\lan \vX_i,\vDelta\ran|\le \|\vX_i\|_{op}\|\vDelta\|_*\le  4\sqrt{2r^*}C_0\sqrt{d_1+d_2}=:B.
}
Note that the map $u \mapsto u^2$ is Lipschitz on $[-B,B]$ with constant $2B$. Hence, the contraction property of the Rademacher process (see Theorem 2.3 in \cite{koltchinskii2011oracle}) gives
\al{
\mbE_{\sigma|\vX}\left[\sup_{\vDelta\in \calT_1}\left|\frac{1}{n}\sum_{i=1}^n\sigma_if_{\vDelta}\right|\right] \le CB\mbE_{\sigma|\vX}\left[\sup_{\vDelta\in \calT_1}\left|\frac{1}{n}\sum_{i=1}^n\sigma_i \lan \vX_i,\vDelta\ran\mathbf{1}_{\calA_i}\right|\right].
} 
Let 
\eq{
\vQ:=\frac{1}{n}\sum_{i=1}^n\sigma_i\mathbf{1}_{\calA_i}\vX_i,
}
then
\eq{
\sup_{\vDelta\in \calT_1}|\lan \vQ,\vDelta\ran| \le \sup_{\vDelta\in \calT_1} \|\vQ\|_{op}\|\vDelta\|_* \le 4\sqrt{2r^*}\|\vQ\|_{op}. 
}
Thus we have
\eqn{\label{eqn:as02}
\mbE\left[\sup_{\vDelta\in \calT_1} |(\mbP_n -\mbP)f_{\vDelta}|\right] \le CC_0\sqrt{d_1+d_2}r^*\mbE\|\vQ\|_{op}.
}

Fix unit vectors $\vu\in \mbR^{d_1}$ and $\vv\in \mbR^{d_2}$. Consider 
\eq{
\vu\trans \vQ \vv = \frac{1}{n}\sum_{i=1}^n\sigma_i\mathbf{1}_{\calA_i}(\vu\trans \vX_i \vv).
}
Under Assumption \ref{ass:design-noise}, since $|\sigma_i\mathbf{1}_{\calA_i}|\le 1$, 
\eq{
\|\vu\trans \vQ \vv\|_{\psi_2}\le C\frac{\sigma_X}{\sqrt{n}},
}
and hence for any $s>0$,
\eq{
P(|\vu\trans \vQ \vv|\ge s)\le 2\exp\left(-C\frac{ns^2}{\sigma_X^2}\right).
}
Let $\calN^{d_1}$ and $\calN^{d_2}$ be $1/4$-nets of the unit spheres with
$|\calN^{d_1}|\le 9^{d_1}$ and $|\calN^{d_2}|\le 9^{d_2}$. Then the standard net argument as in the proof of Lemma \ref{lem:Xop} gives
\eq{
\left\|\vQ\right\|_{op} \le 2 \max_{\vu\in \calN^{d_1},\vv\in \calN^{d_2}}\left|\vu\trans \vQ\vv\right|.
}
Applying the union bound,
\eq{
P(\left\|\vQ\right\|_{op} \ge 2s)\le 2\cdot 9^{d_1+d_2}\exp\left(-C\frac{ns^2}{\sigma_X^2}\right).
}
By the tail integral identity $\mbE\|\vQ\|_{op}=\int_0^\infty P(\|\vQ\|_{op}\ge u)du$, we can get that
\eqn{\label{eqn:as03}
\mbE\|\vQ\|_{op}\le  C\sigma_X\sqrt{\frac{d_1+d_2}{n}}.
}
Combining \eqref{eqn:as02} and \eqref{eqn:as03} gives   
\eq{
\mbE\left[\sup_{\vDelta\in \calT_1} |(\mbP_n -\mbP)f_{\vDelta}|\right] \le CC_0\sqrt{d_1+d_2}\sigma_X r^*\sqrt{\frac{d_1+d_2}{n}}.
}

On the other hand, since $Ef_{\vDelta}^2(\vX)\lesssim 1$ and $f_{\vDelta}(X)=\mathbf{1}_{\calA} \lan \vX,\vDelta \ran^2\le B^2$ on $\calT_1$, we can apply Talagrand's concentration inequality to get that, with probability at least $1-e^{-t'}$,
\al{
 \sup_{\vDelta\in \calT_1} |(\mbP_n -\mbP)f_{\vDelta}| &\lesssim  \mbE\left[\sup_{\vDelta\in \calT_1} |(\mbP_n -\mbP)f_{\vDelta}| \right] + \sqrt{\frac{t'}{n}}+\frac{B^2t'}{n}\\
 &\lesssim  \frac{r^*(d_1+d_2)}{\sqrt{n}} +\sqrt{\frac{t'}{n}}+\frac{B^2t'}{n}.
}
Taking $t'\asymp d_1+d_2+t$, for $n$ satisfying that
\eq{
n \gtrsim (r^*)^2(d_1+d_2+t)^2,
}
we have with probability at least $1-e^{-C(d_1+d_2+t)}$,
\eq{
\sup_{\vDelta\in \calT_1} |(\mbP_n -\mbP)f_{\vDelta}|\le \frac{k_1}{4}.
}
Equivalently, 
\eqn{\label{eqn:as06}
\sup_{\vDelta\in\calC}\frac{|(\mbP_n -\mbP)f_{\vDelta}|}{\|\vDelta\|_F^2}\le \frac{k_1}{4}.
}
Therefore, \eqref{eqn:as04}, \eqref{eqn:as05} and \eqref{eqn:as06} combined gives 
\eq{
\frac{1}{n}\sum_{i=1}^n\mathbf 1_{\calA_i}\lan \vX_i,\vDelta\ran^2 \ge \frac{k_1}{2}\|\vDelta\|_F^2- \frac{k_1}{4}\|\vDelta\|_F^2=\frac{k_1}{4}\|\vDelta\|_F^2.
}
Consequently,
\eq{
\inf_{\|\vDelta'\|_*\le \tau,\vDelta\in \calC} \frac{\lan \vDelta, \wh{\bm{\calI}}(\vTheta^*+\vDelta')[\vDelta] \ran}{\|\vDelta\|_F^2} \ge \frac{m_0k_1}{4}:=\kappa_I.
}
\end{proof}

\begin{lemma}\label{lm:grad_op1}
Let $\varepsilon_i:=\phi'(\lan \vX_i,\vTheta^*\ran)-Y_i$, $i=1,\ldots,n$. Suppose that Assumption A holds. Then
there exists a constant $C>0$ such that, with probability at least  $1-e^{-Cn}-e^{-C(d_1+d_2+\log n+t)}$,  
\eq{
\left\|\frac{1}{n}\sum_{i=1}^n\varepsilon_i\vX_i\right\|_{op} \le C\nu\sigma_X\left(
 \sqrt{\frac{d_1+d_2+\log n+t}{n}}
+
 \frac{(d_1+d_2+\log n+t)^{3/2}}{n}
\right),
}
provided that $n\gtrsim d_1+d_2$. If $n\gtrsim (d_1+d_2+\log n+t)^2$, the 2nd term above can be ignored.
\end{lemma}

\begin{proof}
Write 
\eq{
\frac{1}{n}\nabla \calL(\vTheta^*)=\frac{1}{n}\sum_{i=1}^n\varepsilon_i\vX_i.
}
Fix unit vectors $\vu\in \calS^{d_1-1}$ and $\vv\in \calS^{d_2-1}$, and define
\eq{
a_i:=a_i(\vu,\vv):=\vu^\top \vX_i \vv,\qquad
Z_i:=Z_i(\vu,\vv):=\varepsilon_i a_i .
}
Then
\eq{
\vu^\top\Big(\frac{1}{n}\nabla\calL(\vTheta^*)\Big)\vv
=\frac{1}{n}\sum_{i=1}^n Z_i.
}
By Assumption \ref{ass:design-noise}, conditioning on $\bm\calX:=\{\vX_i\}_{i=1}^n$, for any $|\lambda|< 1/(\nu|a_i|)$,
\eq{
\mbE \left[\exp(\lambda Z_i)\mid \bm \calX \right]
=\mbE \left[\exp(\lambda a_i\varepsilon_i)\mid \vX_i\right]
\le \exp \left(\frac{\lambda^2\nu^2 a_i^2}{2}\right).
}
Moreover, $\mbE[Z_i\mid \vX_i]=a_i\mbE[\varepsilon_i\mid \vX_i]=0$. Conditional on $\bm\calX$, $\{Z_i\}_{i=1}^n$ are independent with mean zero. By the Bernstein inequality derived from the above exponential bound
(see, e.g., (2.18) in \cite{wainwright2019high}), for any $s>0$,
\eqn{\label{eqn:bern-cond}
P \left(\left|\frac{1}{n}\sum_{i=1}^n Z_i\right|\ge s\ \Big|\ \bm\calX\right)
\le
2\exp \left(
-Cn\min\left\{
\frac{s^2}{\nu^2\cdot \frac1n\sum_{i=1}^n a_i^2},
\frac{s}{\nu\cdot \max_{1\le i\le n}|a_i|}
\right\}
\right).
}

Let $\calN^{d_1}$ and $\calN^{d_2}$ be $1/4$-nets of $\mathbb S^{d_1-1}$
and $\mathbb S^{d_2-1}$, with $|\calN^{d_1}|\le 9^{d_1}$ and
$|\calN^{d_2}|\le 9^{d_2}$. The standard net argument yields that for any matrix $\vA \in \mbR^{d_1\times d_2}$, $\|\vA\|_{op}\le 2\max_{\vu\in\calN^{d_1},\ \vv\in\calN^{d_2}} |\vu^\top \vA \vv|$. Hence, 
\eqn{ \label{eqn:net-reduce}
\left\|\frac{1}{n}\nabla\calL(\vTheta^*)\right\|_{op}
\le
2\max_{\vu\in\calN^{d_1},\ \vv\in\calN^{d_2}}
\left|\frac{1}{n}\sum_{i=1}^n Z_i(\vu,\vv)\right|.
}
Define the event
\al{
\calE_a:=
&\left\{
\max_{\vu\in\calN^{d_1}, \vv\in\calN^{d_2}}\frac1n\sum_{i=1}^n a_i(\vu,\vv)^2
\le C_1\sigma_X^2
\right\}\\
& \cap
\left\{
\max_{\vu\in\calN^{d_1}, \vv\in\calN^{d_2}}\max_{1\le i\le n}|a_i(\vu,\vv)|
\le C_2\sigma_X\sqrt{d_1+d_2+\log n+t}
\right\},
}
where $C_1,C_2>0$ are sufficiently large constants.

Fix $(\vu,\vv)\in\calN^{d_1}\times\calN^{d_2}$ and $i\in\{1,\dots,n\}$.
By Assumption \ref{ass:design-noise}, $a_i$ is sub-Gaussian, hence $a_i^2-\mbE[a_i^2]$ is sub-exponential with $\|a_i^2-\mbE[a_i^2]\|_{\psi_1}\le C\|a_i\|_{\psi_2}^2\le C\sigma_X^2$. By the Bernstein inequality for sub-exponential random variables, for any $t>0$,
\eq{
P\left(\left|\frac{1}{n}\sum_{i=1}^n(a_i^2-\mbE[a_i^2])\right|\ge t\right)\le 2\exp\left(-Cn\min\left\{\frac{t^2}{\sigma_X^4},\frac{t}{\sigma_X^2}\right\}\right).
}
On the other hand, we have $\mbE[a_i^2]\le C\sigma_X^2$ since $a_i$ is sub-Gaussian with parameter $\sigma_X$. Consequently, taking $t\asymp\sigma_X^2$,
\eqn{\label{eqn:aibound1}
P\left(\frac{1}{n}\sum_{i=1}^n a_i^2 \ge C\sigma_X^2\right) \le 2e^{-Cn}.
}
Then, applying the union bound over
$|\calN^{d_1}\times\calN^{d_2}|\le 9^{d_1+d_2}$ gives
\eq{
P\left(\max_{\vu\in\calN^{d_1}, \vv\in\calN^{d_2}}\frac1n\sum_{i=1}^n a_i(\vu,\vv)^2
\ge C\sigma_X^2\right)  \le 2\cdot 9^{d_1+d_2}e^{-Cn}\le e^{-Cn},
}
where the last inequality can be obtained when $n\gtrsim d_1+d_2$.
 
Similarly, since $P(|a_i(\vu,\vv)|\ge x)\le 2\exp(-Cx^2/\sigma_X^2)$, taking $x=C\sigma_X\sqrt{d_1+d_2+\log n+t}$ and applying the union bound gives
\aln{\label{eqn:aibound2}
P \left(
\max_{\vu\in\calN^{d_1},\vv\in\calN^{d_2}}\max_{1\le i\le n}|a_i(\vu,\vv)|
\ge C\sigma_X\sqrt{d_1+d_2+\log n}
\right)
&\le 2\cdot 9^{d_1+d_2}\cdot n\cdot e^{-C(d_1+d_2+\log n+t)} \nn \\
&\le  e^{-C(d_1+d_2+\log n+t)}.
}
Combining \eqref{eqn:aibound1} and \eqref{eqn:aibound2} we obtain
\eqn{\label{eqn:Pa}
P(\calE_a^c)\le e^{-Cn}+e^{-C(d_1+d_2+\log n+t)},
}
for $C$ that can be sufficiently large.

On the event $\calE_a$, we have
\eq{
\frac1n\sum_{i=1}^n a_i^2 \le C_1\sigma_X^2,
\qquad
\max_{1\le i\le n}|a_i|\le C_2\sigma_X\sqrt{d_1+d_2+\log n+t}.
}
Plugging these into \eqref{eqn:bern-cond} yields that on $\calE_a$,
\eq{
P \left(\left|\frac{1}{n}\sum_{i=1}^n Z_i\right|\ge s\ \Big|\ \calX\right)
\le
2\exp \left(
-Cn\min\left\{
\frac{s^2}{\nu^2\sigma_X^2},
\frac{s}{\nu\sigma_X\sqrt{d_1+d_2+\log n+t}}
\right\}
\right).
}
Now set
\begin{equation}\label{eqn:s-choice}
s:=C\nu\sigma_X\left\{
 \sqrt{\frac{d_1+d_2+\log n+t}{n}}
+
\frac{(d_1+d_2+\log n+t)^{3/2}}{n}
\right\},
\end{equation}
with $C>0$ sufficiently large. Then
\eq{
P \left(\left|\frac{1}{n}\sum_{i=1}^n Z_i(\vu,\vv)\right|\ge s\ \Big|\ \calX\right)
\le 2e^{-C(d_1+d_2+\log n+t)},
\qquad\text{on }\calE_a.
}
Applying the union bound over at most $9^{d_1+d_2}$ pairs $(\vu,\vv)\in\calN^{d_1}\times\calN^{d_2}$ gives
\eqn{\label{eqn:union-net}
P \left(
\max_{\vu\in\calN^{d_1},\vv\in\calN^{d_2}}
\left|\frac1n\sum_{i=1}^n Z_i(\vu,\vv)\right|\ge s \Big|\bm\calX
\right)
\le  9^{d_1+d_2}e^{-C(d_1+d_2+\log n+t)}
\le e^{-C(d_1+d_2+\log n+t)}.
}
Combining \eqref{eqn:net-reduce} and \eqref{eqn:union-net}, we conclude that on $\calE_a$,
\eqn{\label{eqn:grad-op-onEa}
\mbP \left(
\left\|\frac{1}{n}\nabla\calL(\vTheta^*)\right\|_{op}
\ge 2s
\ \Big|\ \bm\calX
\right)
\le e^{-C(d_1+d_2+\log n+t)}.
}

Finally, by \eqref{eqn:Pa} and \eqref{eqn:grad-op-onEa},
\al{
\mbP \left(
\left\|\frac{1}{n}\nabla\calL(\vTheta^*)\right\|_{op}
\ge 2s
\right)
&\le
\mbP(\calE_a^c)
+\mbE \left[
\mbP \left(
\left\|\frac{1}{n}\nabla\calL(\vTheta^*)\right\|_{op}
\ge 2s
\Big|\bm\calX
\right)\mathbf 1_{\calE_a}
\right] \\
&\le e^{-Cn}+e^{-C(d_1+d_2+\log n+t)},
}
for sufficiently large $C$.
Therefore, with probability at least $1-e^{-Cn}-e^{-C(d_1+d_2+\log n+t)}$,
\eq{
\left\|\frac{1}{n}\nabla\calL(\vTheta^*)\right\|_{op}
\le
C\nu\sigma_X\left(
\sqrt{\frac{d_1+d_2+\log n+t}{n}}
+
 \frac{(d_1+d_2+\log n+t)^{3/2}}{n}
\right).
}
This completes the proof.

\end{proof}

\begin{lemma}\label{lem:square}
Let $\{\vX_i\}_{i=1}^n$ be i.i.d. copies of $\vX\in\mbR^{d_1\times d_2}$ and $\calC$ be the cone defined in \eqref{eqn:cone}. Assume ${\rm vec}(\vX)$ is sub-Gaussian with parameter $\sigma_X$ and that
\eq{
n \gtrsim (r^*)^2(d_1+d_2+\log n+t)^2,
}
Then with probability at least $1-e^{-C(d_1+d_2+\log n+t)}$,
\eq{
\sup_{\vDelta\in \calC} \frac{1}{n}\sum_{i=1}^n\lan \vX_i, \vDelta\ran^2 \le C\|\vDelta\|_F^2.
}
\end{lemma}
\begin{proof}
Let 
\eq{
\calE_T:=\left\{\max_{1\le i\le n}\|\vX_i\|_{op}\le T\right\} \qquad \text{with } T:=C\sigma_X\sqrt{d_1+d_2+\log n+t}.
}
Then, for any $\vDelta$,
\eqn{\label{eqn:split}
\frac{1}{n}\sum_{i=1}^n\lan \vX_i, \vDelta\ran^2 = \underbrace{\frac{1}{n}\sum_{i=1}^n\lan \vX_i, \vDelta\ran^2 \mathbf{1}\left\{\|\vX_i\|_{op}\le T\right\}}_{=:A(\vDelta)} + \frac{1}{n}\sum_{i=1}^n\lan \vX_i, \vDelta\ran^2 \mathbf{1}\left\{\|\vX_i\|_{op}> T\right\}.
}
On $\calE_T$, we have $\mathbf{1}\left\{\|\vX_i\|_{op}> T\right\}=0$ for all $i$, hence
\eqn{\label{eqn:split_sec}
\sup_{\vDelta \in \calC} \frac{1}{n}\sum_{i=1}^n\lan \vX_i, \vDelta\ran^2 \mathbf{1}\left\{\|\vX_i\|_{op}> T\right\}=0 \qquad \text{on }\calE_T.
}
Moreover, by Lemma \ref{lem:Xop}, we have  $P(\calE_T^c)\le 2\exp\{-C(d_1+d_2+\log n+t)\}$.

It remains to control the first term $A(\vDelta)$ on the RHS of \eqref{eqn:split} on $\calE_T$.  Denote
\eq{
\calT_1:=\{\vDelta \in \calC: \|\vDelta\|_F=1\}.
}
We decompose
\eqn{\label{eqn:a_decomp}
\sup_{\vDelta\in \calT_1}  A(\vDelta) \le \sup_{\vDelta\in \calT_1} \mbE[A(\vDelta) ] + \sup_{\vDelta \in \calT_1} \left|A(\vDelta)- \mbE[A(\vDelta)] \right|.
}
The first term above satisfies
\eqn{\label{eqn:a_expect}
\sup_{\vDelta\in \calT_1}\mbE[A(\vDelta)]\le \mbE[\lan \vX, \vDelta\ran^2] = \sup_{\vDelta\in \calT_1}\vecop(\vDelta)\trans \vSigma \vecop(\vDelta) \le \sup_{\vDelta\in \calT_1}\lambda_{\max}(\vSigma)\|\vDelta\|_F^2 = \sigma_X^2.
}
Now consider the second term of \eqref{eqn:a_decomp}. By symmetrization
\eq{
\mbE\left[\sup_{\vDelta \in \calT_1} \left|A(\vDelta)- \mbE[A(\vDelta)] \right|\right] \le 2 \mbE\left[\sup_{\vDelta \in \calT_1} \left|\frac{1}{n}\sum_{i=1}^n\sigma_i\mathbf{1}\{\|\vX_i\|_{op}\le T\}\lan \vX_i, \vDelta\ran^2\right|\right],
}
where $\sigma_i$ are i.i.d. Rademacher variables independent of $\{\vX_i\}$.

For $\vDelta \in \calT_1$, we have
\eq{
\mathbf{1}\{\|\vX_i\|_{op}\le T\}|\lan \vX_i, \vDelta\ran|\le T\|\vDelta\|_*\le 4\sqrt{2r^*}T=:B.
}
The contraction inequality yields
\eq{
\mbE \left[\sup_{\vDelta \in \calT_1} \left|\frac{1}{n}\sum_{i=1}^n\sigma_i\mathbf{1}\{\|\vX_i\|_{op}\le T\}\lan \vX_i, \vDelta\ran^2\right|\right]\le CB\mbE\left[\sup_{\vDelta \in \calT_1} \left|\frac{1}{n}\sum_{i=1}^n\sigma_i\mathbf{1}\{\|\vX_i\|_{op}\le T\}\lan \vX_i, \vDelta\ran\right|\right].
}
The same as in the proof of Lemma \ref{lm:lm00}, we have
\eq{
\mbE\left[ \left\|\frac{1}{n}\sum_{i=1}^n\sigma_i\mathbf{1}\{\|\vX_i\|_{op}\le T\}\vX_i\right\|_{op}\right]\le C\sigma_X\sqrt{\frac{d_1+d_2}{n}}.
}
Therefore,
\eqn{\label{eqn:expect}
\mbE\left[\sup_{\vDelta \in \calT_1} \left|A(\vDelta)- \mbE[A(\vDelta)] \right|\right] \le Cr^*T\sigma_X\sqrt{\frac{d_1+d_2}{n}}= Cr^*\sigma_X^2\sqrt{\frac{(d_1+d_2+\log n+t)(d_1+d_2)}{n}}.
}
Note that $\mathbf{1}\{\|\vX\|_{op}\le T\}\lan \vX_i, \vDelta\ran^2 \le B^2$ and
\eq{
\mbE\left[\left(\mathbf{1}\{\|\vX\|_{op}\le T\}\lan \vX_i, \vDelta\ran^2\right)^2\right] \le \mbE[\lan \vX_i, \vDelta\ran^4]\le C\sigma_X^4,
}
where we used the fact that a sub-Gaussian random variable $Z$ satisfies $\mbE[Z^4]\le C\|Z\|_{\psi_2}^4$ (see, e.g., (2.15) in \cite{vershynin2018high}), since $\lan \vX_i, \vDelta\ran$ is sub-Gaussian with $\|\lan \vX, \vDelta \ran \|_{\psi_2} \lesssim \sigma_X\|\vDelta\|_F$. Applying Talagrand's concentration inequality, for any $t'>0$, with probability at least $1-e^{-t'}$,
\al{
&\sup_{\vDelta \in \calT_1} \left|A(\vDelta)- \mbE[A(\vDelta)] \right|\\
\le &C\left(\mbE\left[\sup_{\vDelta \in \calT_1} \left|A(\vDelta)- \mbE[A(\vDelta)] \right|\right] + \sqrt{\frac{t'}{n}}+\frac{B^2t'}{n}\right)\\
\le & C\sigma_X^2\left(r^*\sqrt{\frac{(d_1+d_2+\log n+t)(d_1+d_2)}{n}}+\sqrt{\frac{t'}{n}}+r^*(d_1+d_2+\log n+t)\frac{t'}{n}\right).
}
Combining with \eqref{eqn:a_decomp} and \eqref{eqn:a_expect}, with probability $1-e^{-t'}$,
\eq{
\sup_{\vDelta\in \calT_1}  A(\vDelta)  \le \sigma_X^2+C\sigma_X^2\left(r^*\sqrt{\frac{(d_1+d_2+\log n +t)(d_1+d_2)}{n}}+\sqrt{\frac{t'}{n}}+r^*(d_1+d_2+\log n+t)\frac{t'}{n}\right).
}
Now choose $t'\asymp d_1+d_2+\log n+t$ and assume
\eq{
n \gtrsim (r^*)^2(d_1+d_2+\log n+t)^2,
}
 we get
\eq{
\sup_{\vDelta\in \calT_1}  A(\vDelta)  \le C.
}

Combining the above with \eqref{eqn:split} and \eqref{eqn:split_sec} yields that, with probability at least $1-\exp\{-C(d_1+d_2+\log n+t)\}$, 
\eq{
\sup_{\vDelta\in \calC} \frac{1}{n}\sum_{i=1}^n\lan \vX_i, \vDelta\ran^2 \le C\|\vDelta\|_F^2.
}
    
\end{proof}

\begin{rmk}
Compared to the existing literature for high-dimensional penalized renewable estimation, a key difference arises which can be seen from the proof of Lemma \ref{lem:grawt}. 
Technically, the reason we can avoid the restrictive condition that $b=o(\log N_b)$  imposed in those works is that our modified approximate loss has gradient $\sum_{j=1}^{b-1} \vR\up{j}+\sum_{j=1}^b\nabla\calL\up{j}(\vTheta^*)$ at $\vTheta^*$, with 
$\vR\up{j}= \vS\up{j}(\vThetaBatch{j})-\vS\up{j}(\vTheta^*)-\bm\calI\up{j}(\vThetaBatch{j})[\vThetaBatch{j}-\vTheta^*].$ It is easily seen that Taylor's expansion leads to that the size of $\vR\up{j}$ is proportional to $\|\vThetaBatch{j}-\vTheta^*\|_F^2$. On the other hand, in the previous works, with the approximation of the loss for previous batches given by $\frac{1}{2} \sum_{j=1}^{b-1}\lan \vTheta-\vThetaBatch{b-1}, \bm\calI\up{j}(\vThetaBatch{j})[\vTheta-\vThetaBatch{b-1}]\ran$, we would have instead $\vR\up{j}=-\vS\up{j}(\vTheta^*)+\bm\calI\up{j}(\vThetaBatch{j})[\vTheta^*-\vThetaBatch{b-1}]$ in which the second term does not cancel with the first term and is proportional to $\|\vThetaBatch{b-1}-\vTheta^*\|_F$, which eventually leads to a bound for $\|\wh\vTheta\up{b}-\vTheta^*\|_F$ which is at least as large as $C'\|\wh\vTheta^{(b-1)}-\vTheta^*\|_F$ for some $C'>1$. This leads to an exponential explosion of error with $b$.
\end{rmk}

\begin{lemma}[Gradient bound for the surrogate loss]\label{lem:grawt}
Recall that the surrogate objective after batch $b$ arrives is given by
\eq{
\wt\calL\up{b}(\vTheta):= \calL\up{b}(\vTheta)+\sum_{j=1}^{b-1}\lan \vS\up{j}(\wh\vTheta_j\up{j})   ,\vTheta \ran +\frac{1}{2}\sum_{j=1}^{b-1} \lan \vTheta-\vThetaBatch{j},\bm{\calI}\up{j}(\vThetaBatch{j})[\vTheta-\vThetaBatch{j}] \ran,
} 
Assume Assumption \ref{ass:design-noise} holds and $\phi'''$ is bounded by a constant $L_\phi$, and that $N_b\gtrsim d_1+d_2$ and $n_j \gtrsim (r^*)^2(d_1+d_2+\log n_j+t_j)^2$ for $j\le b-1$. Also assume $\wh\vDelta_j:=\vThetaBatch{j}-\vTheta^*\in\calC, j\le b-1$. Then with probability at least
\eq{
1- e^{-CN_b}-e^{-C(d_1+d_2+\log N_b+t)}-\sum_{j=1}^{b-1} e^{-C(d_1+d_2+\log n_j+t_j)},
}
we have 
\aln{\label{eqn:grad_bound}
\left\|\frac{1}{N_b}\nabla \wt\calL\up{b}(\vTheta^*)\right\|_{op} \le &
C\nu\sigma_X\left(\sqrt{\frac{d_1+d_2+\log N_b+t}{N_b}}+
\frac{(d_1+d_2+\log N_b+t)^{3/2}}{N_b}\right) \nn\\
&\quad +CL_\phi \sigma_X\sqrt{d_1+d_2+\log N_b+t} \cdot \sum_{j=1}^{b-1}\frac{ n_j}{N_b}\|\vThetaBatch{j}-\vTheta^* \|_F^2.
}
The term  $\frac{(d_1+d_2+\log N_b+t)^{3/2}}{N_b}$ can be ignored if $N_b\gtrsim (d_1+d_2+\log N_b+t)^2.$
\end{lemma}

\begin{proof}
    Differentiating $\wt\calL\up{b}(\vTheta)$ and evaluating at $\vTheta = \vTheta^*$ gives
\aln{\label{eqn:surr_grad}
\nabla \wt\calL\up{b}(\vTheta^*) &= \nabla \calL\up{b}(\vTheta^*) + \sum_{j=1}^{b-1}  \vS\up{j}(\wh\vTheta_j\up{j}) +\sum_{j=1}^{b-1}\bm\calI\up{j}(\vThetaBatch{j})[\vTheta^*-\vThetaBatch{j}]\nn\\
& = \sum_{j=1}^{b-1}\left(\vS\up{j}(\vThetaBatch{j})-\vS\up{j}(\vTheta^*)-\bm\calI\up{j}(\vThetaBatch{j})[\vThetaBatch{j}-\vTheta^*] \right)+\sum_{j=1}^b\nabla\calL\up{j}(\vTheta^*)\nn\\
&=:\sum_{j=1}^{b-1} \vR\up{j}+\sum_{j=1}^b\nabla\calL\up{j}(\vTheta^*),
}
where   
\eq{
\qquad \vR\up{j}:= \vS\up{j}(\vThetaBatch{j})-\vS\up{j}(\vTheta^*)-\bm\calI\up{j}(\vThetaBatch{j})[\vThetaBatch{j}-\vTheta^*].
}
The second term on the RHS of \eqref{eqn:surr_grad} is controlled by Lemma \ref{lm:grad_op1} with $n=N_b$, yielding that, for $N_b\gtrsim d_1+d_2$, with probability at least $1-e^{-CN_b}-e^{-C(d_1+d_2+\log N_b+t)}$,
\eqn{\label{eqn:term1}
\left\|\frac{1}{N_b} \sum_{j=1}^b\nabla\calL\up{j}(\vTheta^*) \right\|_{op}
\le
C\nu\sigma_X\left(
\sqrt{\frac{d_1+d_2+\log N_b+t}{N_b}}
+
\frac{(d_1+d_2+\log N_b+t)^{3/2}}{N_b}
\right).
}
Using Taylor's expansion, we have
\eqn{\label{eqn:rem_1}
\vR\up{j}=\sum_{(\vX_i,Y_i)\in D_j} \left(\phi''(\lan \vX_i,\vXi_i\up{j}\ran)-\phi''(\lan \vX_i,\vThetaBatch{j}\ran)\right)\lan \vX_i,\wh\vDelta_j\ran \vX_i.
   }
   where $\vXi_i\up{j}$ lies on the segment between $\vThetaBatch{j}$ and $\vTheta^*$.
Since $\phi'''$ is bounded by $L_\phi$,
\eq{
\left|\phi''(\lan \vX_i,\vXi_i\up{j}\ran)-\phi''(\lan \vX_i,\vThetaBatch{j}\ran)\right|\le L_\phi|\lan \vX_i, \vXi_i\up{j}-\vThetaBatch{j}\ran|\le L_\phi|\lan \vX_i, \wh\vDelta_j\ran|.
}
Plugging the above into \eqref{eqn:rem_1}, we get
\eq{
\|\vR\up{j}\|_{op} \le L_\phi \sum_{(\vX_i,Y_i)\in D_j}\lan \vX_i, \wh\vDelta_j\ran^2\|\vX_i\|_{op}.
}
By Lemma \ref{lem:Xop}, with probability $1-e^{-C(d_1+d_2+\log N_b+t)}$, we have
\eq{
\|\vR\up{j}\|_{op} \le CL_\phi  \sigma_X\sqrt{d_1+d_2+\log N_b+t}   \sum_{(\vX_i,Y_i)\in D_j}\lan \vX_i, \wh\vDelta_j\ran^2.
}
By Lemma \ref{lem:square}, with probability at least $1- e^{-C(d_1+d_2+\log n_j+t_j)}$, 
\eq{
\sum_{(\vX_i,Y_i)\in D_j}\lan \vX_i, \wh\vDelta_j\ran^2 \le Cn_j\|\wh\vDelta_j\|_F^2,
}
provided that $n_j \gtrsim (r^*)^2(d_1+d_2+\log n_j+t)^2$,
Hence, with probability $1- e^{-C(d_1+d_2+\log N_b+t)}-e^{-C(d_1+d_2+\log n_j+t_j)}$
\eq{
\|\vR\up{j}\|_{op}\le CL_\phi \sigma_X\sqrt{d_1+d_2+\log N_b+t}   n_j\|\wh\vDelta_j\|_F^2.
}
Combining the above with \eqref{eqn:surr_grad} and \eqref{eqn:term1} completes the proof.
\end{proof}

\begin{lemma} \label{lem:deviation}
    Assume ${\rm vec}(\vX)$ is sub-Gaussian with parameter $\sigma_X$ and $\phi'''$ is bounded by a constant $L_\phi$. Also assume $\wh\vDelta_j:=\vThetaBatch{j}-\vTheta^*\in\calC$, $j\le b$. Define the empirical information operators
    \al{
    &\wh{\bm\calI}_b[\vH]
:=\frac{1}{N_b}\sum_{j=1}^b\sum_{i\in D_j}
\phi''\!\left(\lan \vThetaBatch{j},\vX_i\ran\right)\lan \vX_i,\vH\ran \vX_i, \\
    & \wh{\bm\calI}_b^*[\vH]
:=\frac{1}{N_b}\sum_{j=1}^b\sum_{i\in D_j}
\phi''\!\left(\lan \vTheta^*,\vX_i\ran\right)\lan \vX_i,\vH\ran \vX_i.
    }
Then, with probability at least $1-\sum_{j=1}^b e^{-C(\log n_j+t_{1j})}-\sum_{j=1}^b e^{-C(d_1+d_2+\log n_j+t_{2j})}-\sum_{j=1}^b e^{-C(d_1+d_2+\log n_j+t_{3j})}$ 
\eq{
\big\|(\wh{\bm\calI}_b-\wh{\bm\calI}_b^*)[\vH^*]\big\|_{op} \le CL_\phi\sigma_X^2\|\vH^*\|_F\max_{j\le b}\sqrt{\log n_j+t_{1j}}\sqrt{d_1+d_2+\log n_j+t_{2j}}\left(\sum_{j=1}^b\frac{n_j}{N_b}\|\vThetaBatch{j}-\vTheta^*\|_F\right),
}
provided $n_j\gtrsim (r^*)^2(d_1+d_2+\log n_j+t_{3j})^2$. 
\end{lemma}

\begin{proof}
We have
\eqn{\label{eqn:pert_I_Hstar}
(\wh{\bm\calI}_b-\wh{\bm\calI}_b^*)[\vH^*]
=
\frac1{N_b}\sum_{j=1}^b\sum_{i\in D_j}
\Big(\phi''(\lan \vThetaBatch{j},\vX_i\ran)
-\phi''(\lan \vTheta^*,\vX_i\ran)\Big)
\lan \vX_i,\vH^*\ran \vX_i .
}
Since 
$
\Big|\phi''(\lan \vThetaBatch{j},\vX_i\ran)
-\phi''(\lan \vTheta^*,\vX_i\ran)\Big|
\le L_\phi |\lan \vX_i,\wh\vDelta_j\ran|
$,
we have
\eqn{\label{eqn:pert_I_Hstar_bd0}
\big\|(\wh{\bm\calI}_b-\wh{\bm\calI}_b^*)[\vH^*]\big\|_{op}
\le
\frac{L_\phi}{N_b}\sum_{j=1}^b\sum_{i\in D_j}
|\lan \vX_i,\wh\vDelta_j\ran|\cdot
|\lan \vX_i,\vH^*\ran|\cdot
\|\vX_i\|_{op}.
}
For the fixed $\vH^*$, $\lan \vX, \vH^*\ran$ is sub-Gaussian. Therefore, defining
\eq{
\calE_H\up{j}:=\left\{\max_{i\in D_j}|\lan \vX_i, \vH^*\ran|\le K_H\up{j}\right\},\qquad\text{with }K_H\up{j}:=C\sigma_X\|\vH^*\|_F\sqrt{\log n_j+t_{1j}},
}
\eq{
\calE_X\up{j}:=\left\{\max_{i\in D_j}\|\vX_i\|_{op}\le K_X\up{j}\right\}, \qquad \text{with }K_X\up{j}:=C\sigma_X\sqrt{d_1+d_2+\log n_j+t_{2j}},
}
one has $P(\calE_H\up{j}\cap \calE_X\up{j})\ge 1-e^{-C(\log n_j+t_{1j})}-e^{-C(d_1+d_2+\log n_j+t_{2j})} $.

On the event $\calE_H\up{j}\cap \calE_X\up{j}$, we have
\al{
\big\|(\wh{\bm\calI}_b-\wh{\bm\calI}_b^*)[\vH^*]\big\|_{op}
&\le \frac{L_\phi}{N_b}\sum_{j=1}^bK_H\up{j}K_X\up{j}\sum_{i\in D_j}\big|\lan \vX_i,\wh\vDelta_j\ran \big|\\
&\le \frac{L_\phi}{N_b}\sum_{j=1}^bK_H\up{j}K_X\up{j}n_j\left(\frac{1}{n_j}\sum_{i\in D_j}\lan \vX_i,\wh\vDelta_j\ran^2\right)^{1/2}.
}
Furthermore, Lemma \ref{lem:square} implies that if $n_j\gtrsim (r^*)^2(d_1+d_2+\log n_j+t_{3j})^2$, with probability at least $1-e^{-C(d_1+d_2+\log n_j+t_{3j})}$,
\eq{
\frac{1}{n_j}\sum_{i\in D_j}\lan \vX_i,\wh\vDelta_j\ran^2 \le C\|\wh\vDelta_j\|_F^2.
}
Thus, with probability at least $1-\sum_{j=1}^b e^{-C(\log n_j+t_{1j})}-\sum_{j=1}^b e^{-C(d_1+d_2+\log n_j+t_{2j})}-\sum_{j=1}^b e^{-C(d_1+d_2+\log n_j+t_{3j})}$,
\eq{
\big\|(\wh{\bm\calI}_b-\wh{\bm\calI}_b^*)[\vH^*]\big\|_{op} \le CL_\phi\sigma_X^2\|\vH^*\|_F\max_{j\le b}\sqrt{\log n_j+t_{1j}}\sqrt{d_1+d_2+\log n_j+t_{2j}}\left(\sum_{j=1}^b\frac{n_j}{N_b}\|\vThetaBatch{j}-\vTheta^*\|_F\right).
}

\end{proof}

\begin{lemma}\label{lem:oracle}
Let $\{\vX_k\}_{k=1}^{N_b}$ be i.i.d. copies of $\vX$.
    Define the empirical information operator and its population counterpart at $\vTheta^*$:
    \al{
    &\wh{\bm\calI}_b^*[\vH]
:=\frac{1}{N_b}\sum_{k=1}^{N_b}
\phi'' \left(\lan \vTheta^*,\vX_k\ran\right)\lan \vX_k,\vH\ran \vX_k, \\
    &\bm\calI[\vH]
:=\mbE \left[\phi'' \left(\lan \vTheta^*,\vX\ran\right)\lan \vX,\vH\ran \vX\right].
    }
 Assume ${\rm vec}(\vX)$ is sub-Gaussian with parameter $\sigma_X$ and that $\phi''$ is bounded by a constant $L_\phi$.
Then for any $t,t'>0$, with probability at least $1-e^{-C(\log N_b+t)}-e^{-C(d_1+d_2+\log N_b+t')}$,
\aln{\label{eqn:oracle-dev}
\big\|(\wh{\bm\calI}_b^*-\bm\calI)[\vH^*]\big\|_{op}
 \le &
C L_\phi \sigma_X^2\|\vH^*\|_F\left(
\sqrt{\frac{d_1+d_2+\log N_b+t'}{N_b}}
+\frac{d_1+d_2+\log N_b+t'}{N_b}
\right)\nn\\
& + 
C L_\phi \sigma_X^2\|\vH^*\|_F e^{-C(\log N_b+ t)}.
}
\end{lemma}

\begin{proof}
Since $\vecop(\vX)$ is sub-Gaussian with sub-Gaussian parameter $\sigma_X$. Then $\lan \vTheta^*,\vX_k\ran$ is also sub-Gaussian with parameter $\sigma_X\|\vTheta^*\|_F$. 
Fix any $t\ge 0$ and define
\eq{
\calA:=\left\{\max_{1\le k\le N_b}\big|\lan \vTheta^*,\vX_k\ran\big|\le R\right\},\qquad {\mbox{ with }} R:=C_0\sigma_X\|\vTheta^*\|_F\sqrt{\log N_b+t}.
}
We have 
\eqn{\label{eqn:Ac}
\mbP(\calA^c)\le e^{-C(\log N_b+t)}.
}
Define the truncated empirical information operator
\eq{
\wh{\bm\calI}_{b,R}^*[\vH]:=\frac1{N_b}\sum_{k=1}^{N_b}\phi'' \left(\lan \vTheta^*,\vX_k\ran\right)\mathbf{1}\left\{\big|\lan \vTheta^*,\vX_k\ran\big|\le R\right\}\lan \vX_k,\vH\ran \vX_k,
}
and its population counterpart
\eq{
\bm\calI_R[\vH]:=\mbE \left[\phi'' \left(\lan \vTheta^*,\vX\ran\right)\mathbf{1}\left\{\big|\lan \vTheta^*,\vX\ran\big|\le R\right\}\lan \vX,\vH\ran \vX\right].
}
Then
\eqn{\label{eqn:I_decomp}
(\wh{\bm\calI}_b^*-\bm\calI)[\vH^*]=(\wh{\bm\calI}_{b,R}^*-\bm\calI_R)[\vH^*]+(\bm\calI_R-\bm\calI)[\vH^*] \qquad \text{on }\calA.
}
We first bound $\|(\wh{\bm\calI}_{b,R}^*-\bm\calI_R)[\vH^*]\|_{op}$. Fix unit vectors $\vu\in\calS^{d_1-1}$ and $\vv\in\calS^{d_2-1}$, and define
\al{
Z_i(\vu,\vv)
:=
\phi''(\lan \vTheta^*,\vX_i\ran)\mathbf 1\{|\lan \vTheta^*,\vX_i\ran|\le R\} 
\lan \vX_i,\vH^*\ran  (\vu^\top\vX_i\vv).
}
Then
\eq{
\vu^\top(\wh{\bm\calI}_{b,R}^*-\bm\calI_R)[\vH^*]\vv
=
\frac1{N_b}\sum_{i=1}^{N_b}\Big(Z_i(\vu,\vv)-\mbE Z_i(\vu,\vv)\Big).
}
Using the standard product bound for Orlicz norms (if $U,V$ are sub-Gaussian,
then $UV$ is sub-exponential and $\|UV\|_{\psi_1}\le C\|U\|_{\psi_2}\|V\|_{\psi_2}$),
we obtain that for every fixed $(\vu,\vv)$,
\eq{
\|Z_i(\vu,\vv)\|_{\psi_1}
\le
C L_\phi \|\lan \vX,\vH^*\ran\|_{\psi_2} \|\vu^\top\vX\vv\|_{\psi_2}
\le
C L_\phi \sigma_X^2 \|\vH^*\|_F
=: D.
}
By Bernstein's inequality for i.i.d. mean-zero sub-exponential random variables,
for any $s>0$,
\eq{
\mbP \left(
\left|
\frac1{N_b}\sum_{i=1}^{N_b}\Big(Z_i(\vu,\vv)-\mbE Z_i(\vu,\vv)\Big)
\right|
\ge s
\right)
\le
2\exp \left(
-C N_b\min\left\{\frac{s^2}{D^2},\frac{s}{D}\right\}
\right).
}
Then, using the standard covering arguments, taking $s\asymp D(\sqrt{\frac{d_1+d_2+\log N_b+t'}{N_b}}+\frac{d_1+d_2+\log N_b+t'}{N_b})$, with probability at least $1-e^{-C(d_1+d_2+\log N_b+t')}$,
\eqn{\label{eqn:I_decomp_1}
\big\|(\wh{\bm\calI}_{b,R}^*-\bm\calI_R)[\vH^*]\big\|_{op}
\le
C L_\phi\sigma_X^2\|\vH^*\|_F\left(
\sqrt{\frac{d_1+d_2+\log N_b+t'}{N_b}}
+\frac{d_1+d_2+\log N_b+t'}{N_b}
\right).
}

Next, for the second term of \eqref{eqn:I_decomp}, let $\calB:=\{|\lan \vTheta^*,\vX\ran|>R\}$.
Then
\eq{
(\bm\calI_R-\bm\calI)[\vH^*]
=
-\mbE \left[\phi''(\lan \vTheta^*,\vX\ran)\mathbf 1_\calB \lan \vX,\vH^*\ran \vX\right].
}
Hence
\al{
\|(\bm\calI_R-\bm\calI)[\vH^*]\|_{op}
&=
\sup_{\|\vDelta\|_*\le 1}
\Big|\mbE \left[\phi''(\lan \vTheta^*,\vX\ran)\mathbf 1_\calB \lan \vX,\vH^*\ran \lan \vX,\vDelta\ran\right]\Big| \\
&\le
L_\phi\sup_{\|\vDelta\|_*\le 1}
\sqrt{\mbE[\mathbf 1_\calB]} 
\sqrt{\mbE \left[\lan \vX,\vH^*\ran^2 \lan \vX,\vDelta\ran^2\right]}\\
&\le
C L_\phi\sigma_X^2\|\vH^*\|_F \sqrt{\mbP(\calB)}.
}
Finally, since $\lan \vTheta^*,\vX\ran$ is sub-Gaussian with
$\|\lan \vTheta^*,\vX\ran\|_{\psi_2}\le C\sigma_X\|\vTheta^*\|_F$,
\eq{
\mbP(\calB)=\mbP\big(|\lan \vTheta^*,\vX\ran|>R\big)
\le 2\exp \left(-C \frac{R^2}{\sigma_X^2\|\vTheta^*\|_F^2}\right)
\le e^{-C(\log N_b+t)}.
}
Hence
\eqn{\label{eqn:I_decomp_2}
\|(\bm\calI_R-\bm\calI)[\vH^*]\|_{op}
\le
C M \sigma_X^2\|\vH^*\|_F e^{-Ct/2}.
}

Combining \eqref{eqn:Ac}-\eqref{eqn:I_decomp_2} completes the proof.
\end{proof}

\end{document}